# The time penalty of changing research direction

**Hyoung Sun Yoo[1,*], Ye Lim Jung[1], Donggyu Kim[1], Chul Lee[1], Seung-Pyo Jun[1,*]**

[1]Global R&D Data Analysis Center, Korea Institute of Science and Technology Information (KISTI), Seoul, Republic of Korea

[*]Correspondence: H. S. Yoo (hsyoo@kisti.re.kr), S.-P. Jun (spjun@kisti.re.kr)

## Abstract

Scientific progress often requires researchers to change direction, but evidence on the costs of such pivots concerns mainly their impact. Linking Web of Science to OpenAlex, we compare 15.4 million first-authored papers within the careers of 2.9 million researchers. Papers in the top pivot decile follow the researcher’s previous first-authored paper by 1.7 more years than bottom-decile papers (1.2 years adjusting for publication order). This time penalty appears in all 26 fields and five decades, and most of it remains when the next interval is added. Top-decile papers also receive 2.5% fewer citations, but the two penalties track different resources. Smaller citation penalties are associated with coauthors’ prior citations and recorded funding, smaller time penalties with researchers’ own publication experience, and larger citation penalties with their own prior citations. Researchers pivot most in their early papers, when the time penalty is largest, a cost that citation-based assessment may overlook.

## Introduction

Scientific progress often requires researchers to change the direction of their work. When COVID-19 emerged, for example, researchers from across science moved into pandemic research within months[1]. Taking up problems outside one’s previous work is one of several ways in which science moves forward[2,3]. We call such a move a pivot, whether it is a step into a neighbouring topic or a shift into a different field. Leaving familiar work is demanding. The returns from exploring something new are less certain and arrive later than the returns from continuing what one already does well[4]. As knowledge accumulates, reaching the frontier of a new area takes longer[5,6], and inducing researchers to change topics even slightly takes substantial funding[7]. Science may gain from such moves, but the researchers who make them bear the costs.

Most evidence on the costs of changing direction concerns how pivoting work is received. Across millions of papers and patents, the further researchers move from their previous work, the lower the impact of the new work, and preprints that involve larger pivots are less likely to be published[8]. Related research points the same way. Novel work offers a chance of larger rewards, but its citation impact varies more and it is often recognized later[9–12]. Interdisciplinary research is more visible but lowers researchers’ productivity[13] and is funded less often[14], and highly novel proposals receive lower scores from evaluators[15]. Researchers nevertheless switch topics more often than they used to[16]. Most move in small steps[17], guided by what they know and whom they know[18,19], and in many careers a period of exploration followed by focused work marks the start of the most successful phase[20]. As for costs, this evidence mainly shows how pivoting work is received once it has been done.

Much less is known about how long pivots take, and evidence so far comes from particular settings, such as doctoral students who switch disciplines. These students take longer to graduate, even though their publication and citation counts are similar to those of other students[21]. Time matters because careers are evaluated over fixed periods. Appointments, tenure, grants and institutional assessments all weigh what has been produced within a set number of years[22–25]. Moreover, in several disciplines publishing careers have become much shorter[26]. Longer funding horizons, in turn, have been linked to more exploration[25]. Entering a new area can add time at several stages. Researchers have to learn unfamiliar material[27], carry out the research and pass through review and publication, which alone often take many months[28]. A pivot that takes longer can therefore put a researcher at a disadvantage in such evaluations, even if the paper is eventually well cited.

Distinguishing the production of pivoting work from its reception leads us to expect that the time and citation costs are associated with different resources[13]. On the production side, people absorb new knowledge more easily when they already hold related knowledge[29], and learning still takes researchers’ own time[5,27]. Research is increasingly done in teams[30], but working with others brings coordination costs, particularly across organizations[31]. On the reception side, readers judge unfamiliar work partly by who stands behind it. The standing and experience of coauthors can lend it credibility[27,32–34], and funding may do the same, whereas an established identity in one area can make it harder for work outside that area to be recognized[8,35,36]. We therefore expect a researcher’s own experience to be associated with smaller time penalties, coauthors’ standing and funding with smaller citation penalties, and a researcher’s own recognition with larger citation penalties.

Here we measure the time penalty of pivots by comparing each researcher’s first-authored papers with one another across all fields of science. We link Web of Science to OpenAlex and follow 15.4 million first-authored papers by 2.9 million researchers. Like Hill et al.[8], we measure a pivot as the distance between a paper and the researcher’s earlier work, represented here by the topics of earlier first-authored papers. We use a topic hierarchy with four levels[37] and a similarity measure that accounts for how closely topics are related[38] (Fig. 1a). We then examine the time since the previous first-authored paper and the citations received over five years. Large pivots carry a substantial time penalty in every field, and most of it remains after the next paper. They also carry a citation penalty. Coauthors’ standing and recorded funding are associated with smaller citation penalties, whereas the researcher’s own publication experience is associated with smaller time penalties. These results suggest that evaluating and supporting researchers who change direction calls for attention to time as well as to citations.

## Results

### How pivots are measured and who makes them

We measure a pivot as the topical distance between the focal paper and the researcher’s earlier first-authored papers (Fig. 1a). Consider the researcher in the figure. The topics of the first two papers form a profile of the work so far. The third paper has two topics from a neighbouring subfield, one of which had already appeared in the second paper, and its distance from the profile, the pivot score, is 0.306 on a scale from 0 to 1. The fourth paper moves to a different domain, shares nothing with the profile and has a score of 1.000. Scores depend on how far apart topics lie in the OpenAlex hierarchy of topics, subfields, fields and domains, so that a step to a neighbouring topic counts as a small pivot and a move to another domain as a large one. Because the distribution of scores differs between domains and decades (Supplementary Fig. 1a,b), we express each score as a percentile among all papers in the same field and year. The top pivot decile then holds the one paper in ten that moves furthest from its author’s previous work, and the bottom decile the one in ten that stays closest to it.

Pivots are largest early in researchers’ publication careers, among researchers with diverse prior topics and at institutions new to them (Fig. 1b–d). The mean pivot percentile falls from 55.9 for the second first-authored paper to 45.4 for the eleventh and later papers (Fig. 1b). The pivot percentile is 19.3 points higher for researchers in the highest group of prior topic diversity than for those in the lowest group. The corresponding differences for prior publications and prior citations are −6.7 and −1.7 points, respectively (Fig. 1c). Pivots are 13.4 points larger when the institution is new to the researcher and 10.9 points larger when it differs from the institution on the previous paper (Fig. 1d). A change in institution type, for example from a university to a company, is also associated with larger pivots (Supplementary Fig. 1c). These comparisons include differences between researchers.

Since these differences in who pivots and when are systematic, we compare papers by the same researcher in the analyses that follow and account separately for publication order and changes in affiliation.

## Pivots carry a large time penalty in every field and decade

Papers in the top pivot decile follow the researcher’s previous first-authored paper after markedly longer intervals than papers in the bottom decile. For each paper, we measured the interval since the same researcher’s previous first-authored paper and ranked it among all papers in the same field and year, so that a higher percentile means a longer interval than is usual there. When papers by the same researcher are compared, this percentile rises at every step from the lowest to the highest pivot decile (Fig. 2a). Relative to the bottom decile, the interval percentile is already 3.0 points higher in the fifth decile and 13.9 points higher in the top decile (95% CI 13.8 to 14.0). In calendar time, the difference between the top and bottom deciles is 1.72 years, or almost 21 months (Fig. 2d). Part of it reflects where the papers fall in a career, because pivots are largest on a researcher’s early papers (Fig. 1b). After we account for where each paper falls in the researcher’s publication sequence, the difference is 1.20 years. Very long intervals also become more common. The probability that an interval is among the longest 5% in its field and year rises from 1.5% in the bottom decile to 10.1% in the top decile (Fig. 2e).

The time penalty appears in every field, domain and decade (Fig. 2c and Supplementary Fig. 2). Across the 26 fields, the difference between the top and bottom pivot deciles ranges from 10.1 percentile points in economics, econometrics and finance to 16.2 points in materials science (Fig. 2c). Even in the field where it is smallest, papers that move furthest from the researcher’s previous work thus come after intervals that rank 10 points higher than those of papers that stay closest to it. The four broad domains span a similar range, from 10.7 points in the social sciences to 15.3 points in the health sciences (Supplementary Fig. 2c). The penalty is also present in each decade from the 1970s to the 2010s, at between 11.7 and 17.1 points (Supplementary Fig. 2d). Despite differences in publication and collaboration patterns across fields and decades, large pivots are associated with longer intervals in every field and decade.

The time penalty holds within researchers and across alternative specifications (Supplementary Fig. 3a,b). One concern is that researchers who publish slowly may also be the ones who pivot. When the same 15.4 million papers are compared without any adjustment, the difference is 14.4 points, and it is still 13.9 points when each paper is compared only with other papers by the same researcher (Supplementary Fig. 3a). A second concern is career stage, because both pivots and intervals are larger early on. With publication order taken into account the difference is 9.4 points, and without researchers’ second papers it is 9.5 points. A third is mobility, because pivots often accompany a change of institution. Among papers confirmed to have been written at the same institution as the previous one, the difference is 7.3 points. A last concern is that a long interval may simply reflect a period without research. The difference is 12.3 points even when we restrict the comparison to intervals during which the researcher published at least one paper in another author position. Further checks exclude extreme pivot scores (0.99 or higher), restrict the sample to different entry cohorts or assign average ranks to tied outcomes. Across all twelve specifications, the difference ranges from 7.3 to 14.9 points (Supplementary Fig. 3b).

Consistent with the citation penalty for large pivots reported by Hill et al.[8], citation ranks decline across the upper pivot deciles (Fig. 2b). Relative to the bottom decile, papers in the top decile rank 1.6 percentile points lower (95% CI 1.5 to 1.7) and have a 2.5% lower expected citation count over five years (95% CI 1.8 to 3.2%). The unadjusted gap of 4.2 points narrows to 1.6 points when we compare papers by the same researcher and account for field and publication year (Supplementary Fig. 3a). The citation penalty is present in all twelve specifications (Supplementary Fig. 3b). Among papers published by the end of 2019, for which the full citation window is available, every decile above the lowest has a lower citation rank, with a gap of 1.8 points in the top decile (Supplementary Fig. 3c). The estimated difference between the top and bottom deciles is negative in 17 of the 26 fields and in all five decades (Fig. 2c and Supplementary Fig. 2d).

## Most of the time penalty remains after the next paper

Most of the delay preceding a large pivot remains by the time the researcher publishes the next paper as first author (Fig. 2f). If work on a new topic provides a starting point for the next paper, a shorter subsequent interval could make up some of the initial delay. We therefore examined the 11,680,438 first-authored papers for which we also observed the researcher’s next first-authored paper. In this sample, the interval preceding a top-decile paper is 1.52 years longer than that preceding a bottom-decile paper by the same researcher, whereas the subsequent interval is 0.43 years shorter. Across both intervals, 1.09 years of the initial gap remain, or 71.5% (95% CI 71.0 to 72.0%). The share remaining is 90.1% after adjustment for publication order and 63.0% for papers published before 2016, for which there was more time to observe a subsequent paper (Supplementary Fig. 4a).

A shorter interval after a large pivot could reflect a return to an earlier topic or further work on a topic that became familiar through the pivot itself. Both would tend to reduce the size of the next pivot because the researcher’s updated topic profile includes the pivot paper. Adjusting for the next paper’s pivot decile, however, changes the estimated shortening of the interval only slightly, from 0.43 to 0.40 years. The interval remains shorter both after further adjustment for publication order and in a separate analysis of papers published before 2016 (Supplementary Fig. 4b). We observe the next interval only when a researcher publishes again. The shorter interval could therefore reflect differences in the probability of publishing again after large and small pivots. To examine this possibility, we followed all papers published by June 2020 for five years, including those with no subsequent first-authored paper. The probability of another first-authored paper within five years is in fact 7.8 percentage points higher after a top-decile pivot than after a bottom-decile pivot and remains 1.1 points higher after adjustment for publication order. Over ten years, the corresponding differences are 6.0 and 0.6 percentage points for papers published by June 2015 (Supplementary Fig. 4c). Thus, most of the initial delay persists even though researchers are slightly more likely to publish again after a large pivot and, when they do, their next paper appears sooner.

## Coauthors are associated with smaller citation penalties

The citation penalty is smaller on papers with more highly cited coauthors, whereas the time penalty is similar across coauthor citation groups (Fig. 3a). For each coauthored paper, we took the highest prior citation count among its coauthors and converted it to a percentile within the paper’s field and publication year. We used these percentiles to divide coauthored papers into three groups (bottom 30%, middle 40% and top 30%). We considered single-authored papers separately. Within each group, we estimated the difference in citation percentile between the top and bottom pivot deciles. Negative values indicate that large pivots rank lower in citations than small pivots, and positive values indicate that they rank higher. This difference is −6.85 percentile points for single-authored papers and rises from −3.32 to −0.67 and +0.90 points across the three coauthor groups. In the highest group, the citation penalty thus gives way to a small advantage. Its top-to-bottom difference is 7.75 points higher than for single-authored papers and 4.22 points higher than in the lowest group (95% CI 4.02 to 4.42 for the latter comparison). The time penalty varies little across the three coauthor groups (14.2–14.6 points). Grouping papers by coauthors’ prior publications yields the same pattern, with the citation difference rising from −2.84 to +0.24 points from the lowest to the highest group and the time penalty remaining nearly constant at 14.27 and 14.20 points, respectively (Fig. 3b).

In a separate analysis that pools all coauthored papers, the citation penalty is 5.9 percentile points smaller for coauthored than for single-authored papers (1.3 versus 7.2), while the time penalty is 1.4 points larger (14.4 versus 13.0, Supplementary Fig. 5a). At every team size, coauthored papers show a smaller citation penalty and a similar or slightly larger time penalty than single-authored papers (13.1–14.8 versus 13.0 points for the time penalty, Supplementary Fig. 5b). The association of coauthors’ prior citations and publications with smaller citation penalties persists when we sum these measures across coauthors or use the record of a corresponding author other than the first author (Supplementary Fig. 5c,d). In sum, having coauthors, particularly those with extensive publication or citation records, is associated with a smaller citation penalty and a time penalty at least as large as that for single-authored papers.

The citation penalty seen on single-authored papers is absent in all three groups of coauthored papers defined by topical proximity (Fig. 3c). We measured the similarity between the focal paper’s topics and each coauthor’s earlier work and grouped papers by the closest coauthor. The difference in citation percentile between the top and bottom pivot deciles is −7.33 points for single-authored papers and slightly positive in the low, middle and high proximity groups (+0.28, +1.18 and +0.64 points, respectively). The time penalty, however, rises from 11.5 to 15.5 and 17.8 points across these groups, exceeding the 12.9 points for single-authored papers in both the middle and high groups. It also increases from the lowest to the highest group when proximity is summed over all coauthors (12.6 to 15.8 points) or measured for a corresponding author other than the first author (9.7 to 17.7 points, Supplementary Fig. 5c,d). Across all three measures, greater proximity is associated with a larger time penalty despite the absence of a citation penalty in the highest group.

The citation difference also varies with the presence of a funding record, whereas the time penalty is similar in both groups (Fig. 3d). We compared the 2,057,285 papers published in 2018–2020, when funding information in OpenAlex is relatively complete. Among papers without a funding record, those in the top pivot decile rank 3.7 citation percentile points below those in the bottom decile. Among papers with a funding record, they rank 0.6 points above. The time penalty is 11.9 points without a funding record and 12.2 points with one. The difference is only 0.3 points (95% CI −0.1 to 0.7).

## Publication experience is related to smaller time penalties

The time penalty is concentrated in researchers’ first few papers and is smaller among researchers with more prior publications (Fig. 4a–c). Researchers observed for longer contribute more papers late in the publication sequence. To give all researchers the same observation period, we analysed the first ten years of publication histories for researchers who debuted as first authors by 2014. In this sample, the time penalty falls from 12.6 percentile points for the second paper to 1.6 points for the fifth, and the 95% confidence intervals include zero from the eighth paper onwards (Fig. 4a). In the full baseline sample, the penalty falls from 19.7 points for the second paper to 1.2 for the tenth (Fig. 4b). When we measure experience by the number of prior publications as first or corresponding author, the time penalty is 21.5 points in the lowest group and 6.2 in the highest. The excess probability of an interval among the longest 5% likewise falls from 13.5 to 2.6 percentage points (Fig. 4c). By both measures, the time penalty is largest among researchers with the least publication experience.

The association between prior citations and the citation penalty depends on whose citation record we examine. For first authors in the highest group of prior citations, papers in the top pivot decile rank 4.93 citation percentile points below those in the bottom decile, compared with 1.05 points in the lowest group and 0.07 points in the middle group (Fig. 4d). The citation penalty is thus largest when the first author is among the most highly cited, whereas large pivots have a small citation advantage when a coauthor is among the most highly cited (Fig. 3a). In the first ten years of researchers’ publication records, the citation difference is negative at every position in the sequence (−3.8 to −0.5 points), with no consistent increase or decrease across positions (Fig. 4a). Overall, a smaller time penalty is associated most clearly with the researcher’s own publication experience, and a smaller citation penalty with coauthors’ standing and recorded funding.

## Discussion

Most of the time penalty associated with a change of direction is still evident at the next publication. In each of 26 fields and in each of five decades, papers that depart further from a researcher’s previous work appear after longer intervals. The next paper follows sooner, but the time from the paper immediately before a large pivot to the one immediately after it is still more than a year longer than for a small pivot. This pattern is consistent with the idea that the returns to exploration take longer to materialize than the returns to building on familiar knowledge[4]. Past success can encourage researchers to build on familiar approaches[39], whereas entering a new area may require them to master a growing body of knowledge before they can make a contribution[5,27]. Some of that investment may serve subsequent projects, which could help explain the shorter interval that follows. Even so, the time researchers spend establishing a new line of work may affect how much they can publish within a fixed period, regardless of the impact their work eventually achieves.

Conditions associated with a favourable reception for a pivot can coexist with a long interval before publication. This distinction between producing research and gaining recognition for it[13] is particularly clear for coauthored work. Teams of different sizes tend to pursue different kinds of research[40], but the citation penalty is smaller for coauthored papers across the range of team sizes. Researchers often enter a new area with established collaborators[19,41], whose standing may draw attention to unfamiliar work[32,33]. Similarly, inventors entering a new field face a smaller citation disadvantage when they work with someone experienced in that field[27]. Such expertise, however, may also make the demands of a new area more apparent. In peer review, evaluators assess proposals closer to their own expertise more critically[15]. A similar process could operate within a team if a collaborator identifies methods a newcomer must learn or further tests needed to meet the field’s standards. In addition, coordinating this work can itself take time[31]. This could help explain why the time penalty is largest when a coauthor’s prior work is closest to the topic. Papers with recorded funding also show a small citation advantage for large pivots alongside a substantial time penalty. A funding acknowledgement may signal to readers that a funder or its reviewers judged the proposed work worth supporting. This signal could lend credibility to work by newcomers to a field and help explain the smaller citation penalty. Securing that support may itself take time, however, as researchers prepare proposals and await funding decisions.

A researcher’s own publication history has two distinct implications for a change of direction. The time penalty is largest early in the publication sequence, when pivots are also largest, and is smaller for researchers with more prior publications. Related knowledge can help researchers absorb unfamiliar ideas[29], an advantage that may become particularly valuable as the knowledge needed to enter a field grows[5]. Experience in bringing earlier projects to publication may also help researchers judge what they need to learn and how to organize the work. Recognition follows a different pattern. The citation penalty is largest among first authors with the most prior citations, even though highly cited coauthors are associated with a smaller citation penalty. This asymmetry is consistent with typecasting[35]. Readers who associate a researcher with an established line of work may be slower to recognize a contribution outside it. A record of successful work may therefore equip researchers to pursue a new direction while shaping expectations that tie their reputation to the old one.

Our findings extend what is known about the consequences of changing research direction. Hill et al.[8] showed for both papers and patents that the impact of new work declines the further researchers move from their previous work. We find the same relationship when we measure pivots using the topics of papers instead of the journals they cite and compare only first-authored papers by the same researcher. The agreement between these approaches suggests that the association between large pivots and lower impact is robust to the choice of measure. Across the sciences, we also quantify a second cost of changing direction, the extra time it takes to publish. Previous evidence on this time cost has come largely from specific settings. Interdisciplinary research is associated with lower productivity[13], and doctoral students who switch disciplines take longer to graduate[21]. Our estimates suggest that these findings reflect a more general pattern across the fields of science and over five decades. Time and impact together thus give a fuller account of what follows a change of direction. The new work tends to appear later and, once published, to be cited less. As scientists switch topics more often than they did in the past[16], these costs may affect a growing number of researchers.

Hiring committees and research assessment panels may underestimate progress on a new line of research if they rely solely on the publication record available at the time of evaluation. The first paper may still be in preparation or may have had little time to attract citations. Asking researchers to document when they changed direction and how far the work has progressed[42] would help panels interpret the publication record in context[43]. For grant renewals, the same principle could inform decisions about continued support[44]. Funders and researchers could agree at the outset on how to assess progress before the first paper appears, allowing time for exploration[25,45]. This is particularly important when evaluating early-career researchers, for whom the time penalty is greatest.

Researchers and their collaborators can also prepare for these costs. The further researchers plan to move from their previous work, the more time they may need. When starting in a new direction, it is therefore worth considering how much time remains before the next evaluation or the end of a contract. Collaboration, in turn, may help work in a new area gain attention. Large pivots made with coauthors, especially highly cited ones, carry much smaller citation penalties than those made alone. The time penalty, however, is no smaller and is greater when coauthors already know the topic well. Even a strong team therefore needs to set aside time for learning. Mentors and senior coauthors are well placed to help with both costs, because pivots and delays are largest on researchers’ early papers. When suggesting a new topic to a junior colleague, they can allow extra time for the first paper to appear. By contributing actively as coauthors, they may also lend the work the credibility that a newcomer has yet to earn, which could substantially reduce the citation penalty.

Flexibility in support also matters when institutions ask researchers to redirect their work towards an urgent public need. During the COVID-19 pandemic, researchers across disciplines moved into pandemic research within months[1]. Medical journals roughly halved the time from submission to publication for COVID-19 papers[46], and many findings circulated first as preprints[47]. These changes brought completed work to readers sooner. However, faster dissemination can do little to shorten the time researchers need to learn about an unfamiliar problem before they have results to share. Institutions and funders that ask researchers to turn to an urgent problem could therefore extend those researchers’ contracts, allow more time before their next evaluation and extend project deadlines. Such flexible support may be especially valuable for early-career researchers.

Our estimates describe associations within researchers’ publication records. Comparing papers by the same researcher accounts for stable individual differences. However, researchers choose when and how far to pivot, and the circumstances prompting a pivot may influence both when the work appears and how it is received. Publication intervals can also span several concurrent projects and include time spent in peer review and publication[28]. First authorship is a less reliable indicator of who led a study when authors are listed alphabetically[48], although the time penalty is also present in economics and mathematics, where this convention is common. Our measures rely on author identifiers and topic assignments in the June 2025 OpenAlex data[49,50], and our analysis of funding records covers papers published in 2018–2020.

These limitations also indicate where further research would be most useful. Project start dates and progress records could help distinguish time spent learning about a new topic from time spent conducting the research. Submission dates and editorial decisions would help isolate the time spent in review. Together, these records could show where the delay could most readily be reduced. Following researchers for longer would show whether the time invested in a new area pays off later, both in their own careers and in advances on which others build. Changes in evaluation rules, contract lengths and funding terms offer opportunities to test which forms of support reduce the time penalty. Pivots that follow the topic of a grant have been associated with higher impact[51]. Data on the work each grant was awarded to support could therefore help identify when funding makes it easier to pursue a new direction. Answers to these questions would help the scientific community share the costs of changing direction with the researchers who now bear them.

# Methods

## Data sources and linkage

We used Web of Science (WoS; Clarivate)[52] and OpenAlex[50], both collected in June 2025. From WoS we took papers classified as articles, and from OpenAlex works of type ‘article’ that Crossref classifies as journal articles, excluding retracted works. We linked the two sources by DOI, which identifies the same paper unambiguously in both, and obtained 36,383,064 papers. OpenAlex supplied author identifiers and author positions, corresponding authors, publication dates, institutions, funding records and topics. Because it identifies authors in all fields, a researcher’s papers can be followed over time. WoS supplied the citations used for all citation measures, including the prior citations of researchers and their coauthors. WoS covers a selected set of journals, so citations to all papers are counted within the same body of literature. OpenAlex assigns up to three topics to each paper and arranges its 4,516 topics in subfields, 26 fields and four domains[37]. All variables are defined in Supplementary Table 1.

## Researchers and analytical sample

We traced each researcher’s publication history through first-authored papers. In most fields, the first author leads the research and makes the largest contribution[53]. A researcher’s first-authored papers thus show the direction and pace of their own research. We kept researchers whose first first-authored paper (their debut) appeared between 1971 and 2020 and who had at least two first-authored papers. Researchers who debuted in 2020 are thus still observed for more than four years. We then excluded author identifiers with exceptionally many papers or exceptionally long careers, which probably combine the records of several people (thresholds in Supplementary Note 1). This left 24,371,988 papers by 4,559,512 researchers. To be able to measure every pivot and order every paper in time, we also excluded researchers with a first-authored paper without topics (273,556 papers) and researchers with two first-authored papers on the same date (3,114,020 papers). All exclusions were made at the level of the researcher. The assembled data comprise 20,984,412 papers by 4,244,371 researchers.

Pivots and preceding intervals are defined from a researcher’s second first-authored paper on, which gives 16,740,041 eligible papers. A comparison within researchers requires at least two eligible papers by the same researcher. The baseline sample therefore leaves out researchers with a single eligible paper and contains 15,419,430 papers by 2,923,760 researchers. Supplementary Table 2 lists the steps and the samples used in each analysis, and Supplementary Table 3 gives descriptive statistics.

## Measuring pivots

As illustrated in Fig. 1a, for a researcher’s $k$th first-authored paper, let $\mathbf{x}$ be a vector over the OpenAlex topics that takes the value 1 for each topic of the paper and 0 otherwise, and let $\mathbf{y}$ count how often each topic was assigned to the researcher’s first-authored papers 1 to $k - 1$. Topics are assigned by the OpenAlex topic classifier[49]. An ordinary cosine similarity between $\mathbf{x}$ and $\mathbf{y}$ treats distinct topics as orthogonal, so only exact topic matches contribute to the dot product. We therefore used the soft cosine similarity[38], which gives weight to pairs of topics according to how closely they are related, and defined the pivot score as one minus this similarity:

$$\text{pivot} = 1 - \frac{\mathbf{x}^{\mathrm{T}}\mathbf{S}\mathbf{y}}{\sqrt{\mathbf{x}^{\mathrm{T}}\mathbf{S}\mathbf{x}}\sqrt{\mathbf{y}^{\mathrm{T}}\mathbf{S}\mathbf{y}}} \tag{1}$$

Each entry of the matrix $\mathbf{S}$ is the share of the four levels of the hierarchy (topic, subfield, field and domain) that two topics have in common. It is 1 for the same topic, 0.75 for different topics in the same subfield, 0.5 for topics in different subfields of the same field, 0.25 for topics in different fields of the same domain and 0 for topics in different domains. The pivot score is 0 when a paper’s topics match the researcher’s earlier profile and 1 when they share no level of the hierarchy with it. A move to a neighbouring topic therefore counts as a small pivot and a move to an unrelated domain as a large one, a distinction that an ordinary cosine does not make. The calculation for Fig. 1a is given step by step in Supplementary Note 2. Hill et al.[8] compared the journals cited in a new work with those cited in a researcher’s earlier work, which describes what the work draws on. Our measure describes what the work is about.

We converted pivot scores into percentiles within field and publication year, giving tied scores the lowest rank among them, and grouped papers into deciles. The distribution of scores differs between domains and decades (Supplementary Fig. 1a,b), and ranking papers within their field and year places them on a common scale. The deciles contain almost equal numbers of eligible papers.

## Publication intervals and citations

The publication interval is the time between the publication date of a paper and that of the same researcher’s previous first-authored paper. It covers the time needed to learn, to conduct and write up the research, and to pass review and publication, as well as the time spent on other projects. Intervals and citations are both skewed, and their typical values differ between fields and years. Our main outcomes are therefore percentiles within field and publication year, as recommended for comparisons across fields[43]. A positive difference in the interval percentile means a longer interval, and a negative difference in the citation percentile means a lower citation rank.

To show the size of the differences in familiar units, we also analysed intervals in years and the probability that an interval is among the longest 5% of its field and year. Differences in years were estimated directly from intervals in years, not converted from percentiles. Citations are those received in WoS in the publication year and the following five years, including self-citations, and we also analysed them as counts. The citation window is complete for papers published in 2019 or earlier, and we repeated the main citation analysis for these papers alone (Supplementary Fig. 3c).

## Comparing papers within researchers

We estimated how outcomes differ between pivot deciles among papers by the same researcher with the model

$$y_{ik} = \sum_{d=2}^{10} \beta_d \, 1[D_{ik} = d] + \alpha_i + \gamma_{ft} + \varepsilon_{ik} \tag{2}$$

where $y_{ik}$ is the outcome of paper $k$ by researcher $i$ and $D_{ik}$ is its pivot decile. The indicator $1[D_{ik} = d]$ equals 1 when the paper falls in decile $d$ and 0 otherwise, and $\varepsilon_{ik}$ is the error term. The researcher fixed effects $\alpha_i$ remove characteristics that differ between researchers but do not change over their observed careers, such as ability, working habits or the period of their debut. The fixed effects $\gamma_{ft}$ for the field $f$ and publication year $t$ of the paper remove differences in publication and citation practices between fields and years. Each coefficient $\beta_d$ is the difference between decile $d$ and the bottom decile, and we report $\beta_{10}$, the difference between the top and bottom deciles, as the time or citation penalty. Using deciles lets us estimate the shape of the relationship without imposing a linear or other functional form in advance. Every researcher whose papers fall into at least two different deciles contributes to the estimates. Standard errors are clustered by researcher.

Citation counts are skewed and include many zeros. We analysed them with a Poisson pseudo-maximum-likelihood model with the same fixed effects, which handles both features without a logarithmic transformation[54,55], and report $100 \times (\exp(\beta_{10}) - 1)$, the percentage difference in expected citations. The two citation measures answer different questions. The percentile measures a paper’s relative position in its field and year. The Poisson model uses citation counts directly and thus captures differences in the number of citations, which can be substantial even for papers close in rank. The probability that an interval is among the longest 5% was estimated with a linear probability model. Fig. 2e shows the share in the bottom decile (1.46%) plus the estimated difference for each decile. Supplementary Table 4 lists the specification of every analysis, and Supplementary Table 6 gives the estimates by decile.

## Preceding and next intervals

To assess how much of the longer preceding interval associated with a large pivot is offset by a shorter next interval, we used the 11,680,438 papers with an observed next first-authored paper. For these papers we estimated equation (2) with three outcomes in years: the preceding interval (from paper $k - 1$ to paper $k$), the next interval (from paper $k$ to paper $k + 1$) and the sum of the two. Because the three models use the same papers and fixed effects, the difference in the sum equals the sum of the two differences. The share of the delay that remains is the difference in the sum divided by the difference in the preceding interval. Its confidence interval was obtained with the delta method, which takes into account the covariance between the two estimates. We repeated the analysis with publication-order fixed effects and for papers published before 2016 with at least nine years of potential follow-up. To check whether the next interval is shorter because the next paper stays closer to familiar work, we added fixed effects for the pivot decile of the next paper.

We also estimated the probability that a next first-authored paper appears within a fixed period after each paper. Papers published by June 2020 were followed for five years and papers published by June 2015 for ten years, so that every paper in an analysis is observed for the same length of time. These linear probability models include researcher and field × publication-year fixed effects, and we show them with and without publication-order fixed effects (Supplementary Table 8).

## Fields, domains and decades

Differences by field were estimated in a single model for all papers in which the pivot deciles are interacted with the 26 fields. The same approach was used for the four domains and publication decades. Estimating all groups in one model with common fixed effects means that their penalties are measured on the same basis. We report penalties for the decades from the 1970s to the 2010s, the decades with a full five-year citation window. Supplementary Fig. 2a,b shows, for comparison, the average outcomes by pivot decile without fixed effects (Supplementary Table 7).

## Collaboration, coauthors and funding

We examined how the penalties differ with collaboration and resources by interacting the pivot deciles with groups of papers, using one characteristic at a time. For each group we report the difference between the top and bottom pivot deciles, and for pairs of groups the difference between these differences, with confidence intervals from the same model. The characteristics are whether a paper has one author or several, the number of authors, three indicators of the coauthors, the same three indicators for a corresponding author other than the first author, and whether funding is recorded.

The coauthor indicators are based on the papers that each coauthor had published as first or corresponding author up to the year before the focal paper. They therefore contain no citations that arrived after it. Prior citations are the citations to those papers, prior publications their number, and topical proximity the soft cosine similarity between their topics and those of the focal paper. For each indicator we used both the highest value among the coauthors (Fig. 3a–c) and the sum over all coauthors (Supplementary Fig. 5c). Prior citations and publications were then ranked within field and publication year. We divided coauthored papers at the 30th and 70th percentiles of each indicator into low, middle and high groups and kept single-authored papers as a separate group, so that collaboration itself is not mixed with the characteristics of the coauthors. We restricted the corresponding-author analysis to papers with a recorded corresponding author. Papers on which the first author is a corresponding author form the reference group. We grouped the remaining papers in the same way using the first corresponding author listed in our OpenAlex data (Supplementary Table 1).

Models of the interval control for the researcher’s own prior citations, which separates coauthors’ standing from that of the researcher. Models of citations also control for career age, the number of years since the researcher’s first first-authored paper. Career age contains the current interval and therefore enters only the citation models. The funding models also control for the logarithm of the number of authors. Because records are more complete for recent years, we analysed corresponding authors for papers published in 2016–2020 (2,539,625 papers, or 2,469,353 for topical proximity) and funding for papers published in 2018–2020 (2,057,285 papers). Estimates are given in Supplementary Tables 10 and 11.

## Publication order and own experience

We estimated the penalties by publication order by interacting the pivot deciles with the position of a paper among the researcher’s first-authored papers (second to tenth, and eleventh or later). Researchers with long careers contribute more late papers than others do. Our main analysis therefore covers the first ten career years of researchers whose estimated debut year (publication year minus career age in years) was 2014 or earlier. The sample includes 7,827,130 eligible papers observed over a common ten-year window for each researcher. This separates differences by publication order from differences in the length of observation. For comparison, we also report estimates for the full baseline sample (15,419,430 papers).

We also grouped papers by the researcher’s own prior publications and prior citations. These are the cumulative numbers of papers published as first or corresponding author, and of citations to them, up to the year before the focal paper, ranked within field and publication year. Groups were divided at the 30th and 70th percentiles of eligible papers. These models control for the logarithm of the number of authors, which separates the researcher’s experience from the size of the team, and the citation models also control for career age. Estimates are given in Supplementary Table 12.

## Describing who pivots

To describe who pivots and when, we averaged pivot percentiles by publication order (Fig. 1b). We then compared pivot percentiles between groups of prior publications, prior citations and prior topic diversity (Fig. 1c) and between papers with and without a change of institution or of institution type since the previous first-authored paper (Fig. 1d and Supplementary Fig. 1c), in models with field × publication-year fixed effects. We measured prior topic diversity using the cumulative topic portfolio of papers published by the researcher as first or corresponding author before the focal paper’s publication date. Each paper contributed a total weight of one, divided equally among its topics. At each of the four hierarchy levels (topic, subfield, field and domain), concentration was calculated as the sum of squared category shares. We defined diversity as one minus the mean of these four concentrations and converted it to a percentile within field and publication year. A paper’s institution is the first institution listed for its first author in OpenAlex, and institution types follow OpenAlex. These comparisons are meant to show who pivots, so they keep the differences between researchers (Supplementary Table 5).

### Robustness checks

We re-estimated the main results in eleven further specifications, each addressing a particular alternative explanation (Supplementary Fig. 3b and Supplementary Table 9). Seven of them concern characteristics that are fixed before the interval begins or concern the measures themselves. To account for career stage, we added publication-order fixed effects and, separately, excluded second papers. To account for changes in the population of researchers and in the length of observation, we analysed researchers who debuted in 1990 or later, in 2000 or later, and by 2014. We also excluded papers with a pivot score of 0.99 or more, some of which may reflect errors in author identification, and gave tied outcomes their average rather than their lowest rank.

Four further specifications concern circumstances that can change along with the interval. We included indicators for a change of institution, a move to an institution new to the researcher and a change of institution type in the same model, with a separate missingness indicator for each. In addition, to assess how much of the delay might be associated with a move, we restricted the sample first to papers without a recorded change of institution and then to papers for which the same institution was confirmed. Finally, we restricted it to intervals in which the researcher published in other author positions, which leaves out periods without any publication activity. To show how far the raw differences reflect who pivots, we also compared the same papers without fixed effects, with field × publication-year fixed effects and with researcher fixed effects added (Supplementary Fig. 3a).

### Statistics and reproducibility

All tests are two-sided. Confidence intervals are at the 95% level and are based on standard errors clustered by researcher. For raw averages (Fig. 1b, Supplementary Fig. 2a,b and Supplementary Table 5), they are based on the standard error of the mean. Because the samples are very large, we interpret the results by the size of the differences and their confidence intervals. All papers that met the criteria described above were included. We ran the analyses in R 4.4.2 using the packages data.table (version 1.16.2) and fixest (version 0.14.0).

### Use of large language models

ChatGPT (OpenAI, version 6.3 Astra) and Claude (Anthropic, version Opus 5.6) were used to translate the manuscript into English, check grammar and spelling, and review and organize the R code used in the analyses. The authors designed the study, ran all analyses, checked all outputs against the estimation results and take full responsibility for the content.

## Data availability

OpenAlex data are openly available at https://openalex.org. Web of Science data are available from Clarivate under licence and cannot be redistributed by the authors.

## Code availability

The R code that constructs the analytical data and reproduces the results in the figures and tables is available at Zenodo (https://doi.org/10.5281/zenodo.25746051) under the MIT License. The record also contains the OpenAlex topic hierarchy used in the analysis.

## Funding

This work was supported by the Korea Institute of Science and Technology Information [grant number K26L2M3C6].

## Competing interests

The authors declare no competing interests.

## Additional information

Supplementary Information follows the main figures.

# Figures

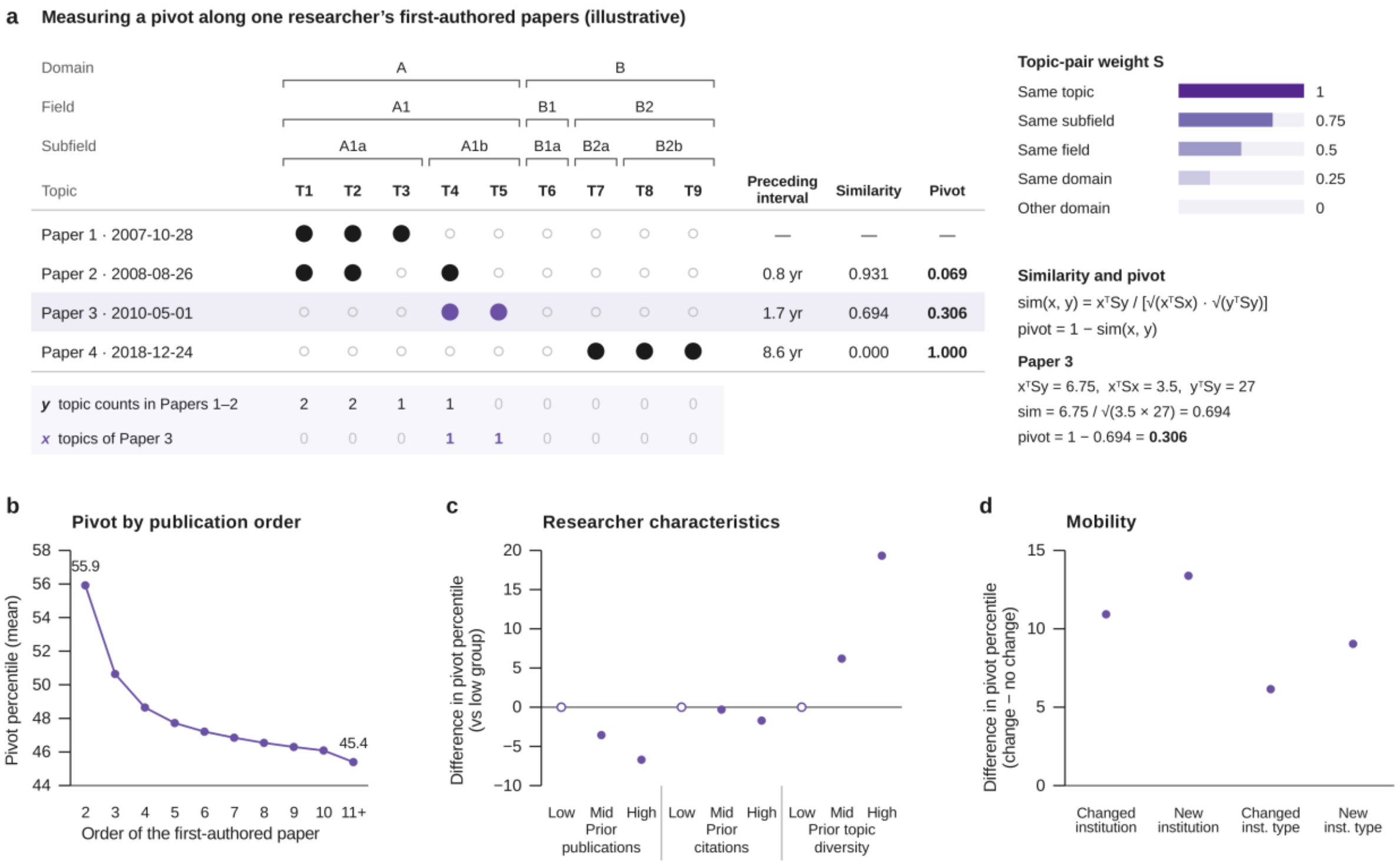

**Fig. 1 | How pivots are measured and who makes them. a**, Measurement, illustrated with a hypothetical researcher whose four first-authored papers cover a subset of nine topics (T1 to T9) from two domains (filled circles). The preceding interval is the time since the previous first-authored paper. The pivot compares the topics of paper $k$ ($\mathbf{x}$) with the topic counts of the researcher’s earlier papers ($\mathbf{y}$), using weights $\mathbf{S}$ equal to the share of the four hierarchy levels that two topics have in common. Paper 3 (highlighted) moves to a neighbouring subfield. Its soft cosine similarity to the earlier profile is 0.694, giving a pivot score of 0.306. Paper 4 moves to another domain and has a pivot of 1.000. Pivot scores are ranked within field and publication year and shown as percentiles in **b–d** and as deciles in Figs. 2–4. **b**, Average pivot percentile by the order of the first-authored paper (2, second; 11+, eleventh or later). **c**, Difference in pivot percentile from the low group (open markers) for papers whose first author is in the middle (Mid) or high group of prior publications, prior citations and prior topic diversity, each measured before the paper. Groups are divided at the 30th and 70th percentiles of eligible papers. **d**, Difference in pivot percentile between papers with and without a change since the previous first-authored paper: a different institution, an institution new to the researcher, a different type of institution and a type new to the researcher. Panels **b–d** use the 16,740,041 eligible papers by 4,244,371 researchers; papers with unknown institutions are left out of **d**. Differences in **c** and **d** are estimated with field × publication-year fixed effects. Error bars, 95% confidence intervals based on standard errors clustered by researcher (**b**, standard error of the mean); most are narrower than the markers. The calculation in **a** is explained in Supplementary Note 2, and selected estimates are given in Supplementary Table 5.

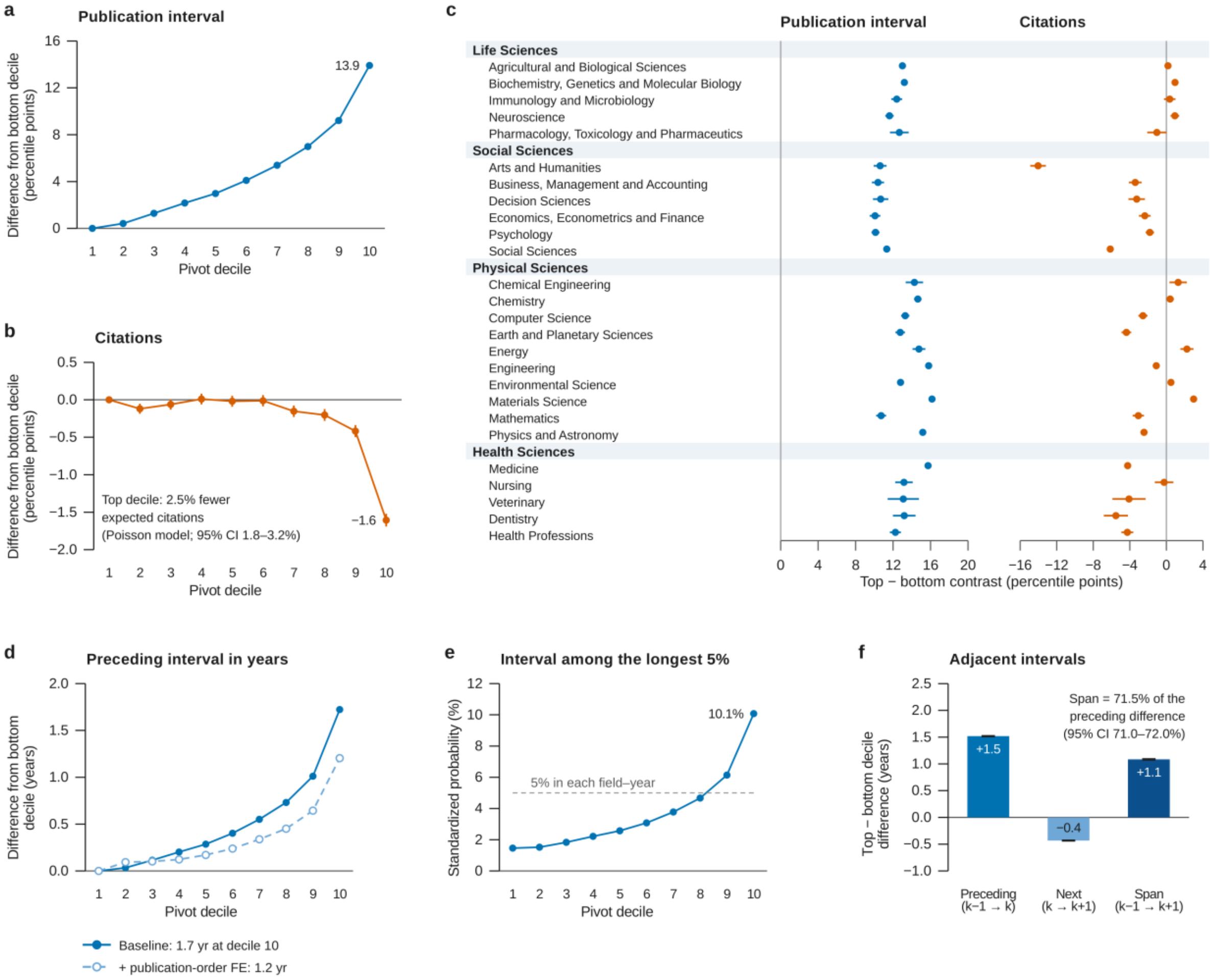

**Fig. 2 | Pivots carry a large and persistent time penalty.** **a,b**, Differences from the bottom pivot decile in the percentile of the publication interval (**a**) and of citations (**b**), estimated among papers by the same researcher with researcher and field × publication-year fixed effects (15,419,430 papers by 2,923,760 researchers). Pivot deciles and outcome percentiles are defined within field and publication year. Citations are counted in the publication year and the next five years. The note in **b** gives the difference in expected citations in the top decile from a Poisson model with the same fixed effects (15,219,079 papers). **c**, Differences between the top and bottom pivot deciles in the percentiles of the interval (left) and of citations (right) for 26 fields grouped by domain, from one model per outcome in which pivot deciles are interacted with fields. **d**, Difference from the bottom decile in the interval measured in years, without (filled markers) and with (open markers) publication-order fixed effects. **e**, Probability that the interval is among the longest 5% of its field and year: the share in the bottom decile (1.46%) plus the differences estimated with a linear probability model. The dashed line marks 5%. **f**, Differences between the top and bottom deciles in the preceding interval (from paper $k - 1$ to $k$), the next interval (from $k$ to $k + 1$) and their sum (span), estimated for the 11,680,438 papers by 2,108,528 researchers with an observed next first-authored paper. The note gives the share of the preceding difference that remains, with its 95% confidence interval. Error bars, 95% confidence intervals based on standard errors clustered by researcher; most are narrower than the markers. Selected estimates are given in Supplementary Tables 6–8.

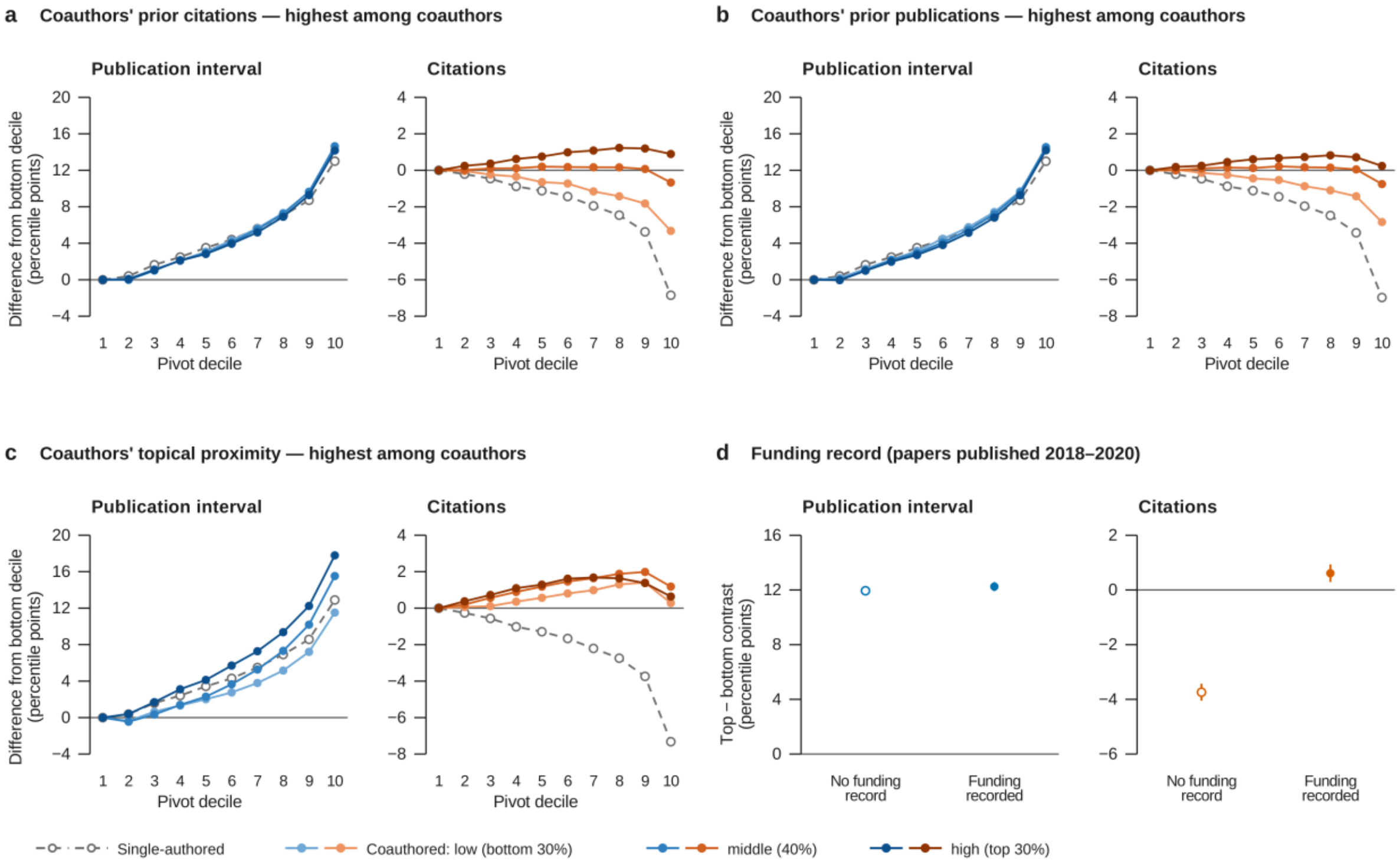

**Fig. 3 | Coauthors and funding are associated with smaller citation penalties but not with smaller time penalties.** **a**–**c**, Differences from the bottom pivot decile in the percentiles of the publication interval (left) and of citations (right) for single-authored papers and for coauthored papers grouped by the highest value among the coauthors of their prior citations (**a**), prior publications (**b**) and topical proximity to the paper (**c**). Prior citations and publications are based on the papers that each coauthor had published as first or corresponding author up to the year before publication, and are ranked within field and publication year. Topical proximity is the similarity between the topics of those papers and the topics of the focal paper. Coauthored papers are divided at the 30th and 70th percentiles of each indicator (low, bottom 30%; middle, 40%; high, top 30%). Each panel uses one model per outcome in which pivot deciles are interacted with the groups, with researcher and field × publication-year fixed effects. Models of the interval control for the first author’s own prior citations, and models of citations also for career age (15,419,430 papers by 2,923,760 researchers). **d**, Differences between the top and bottom pivot deciles for papers without (open markers) and with (filled markers) a funding record, for 2,057,285 papers published in 2018–2020. Controls are as in **a**–**c**, plus the logarithm of the number of authors. Error bars, 95% confidence intervals based on standard errors clustered by researcher; most are narrower than the markers. Selected estimates are given in Supplementary Tables 10 and 11.

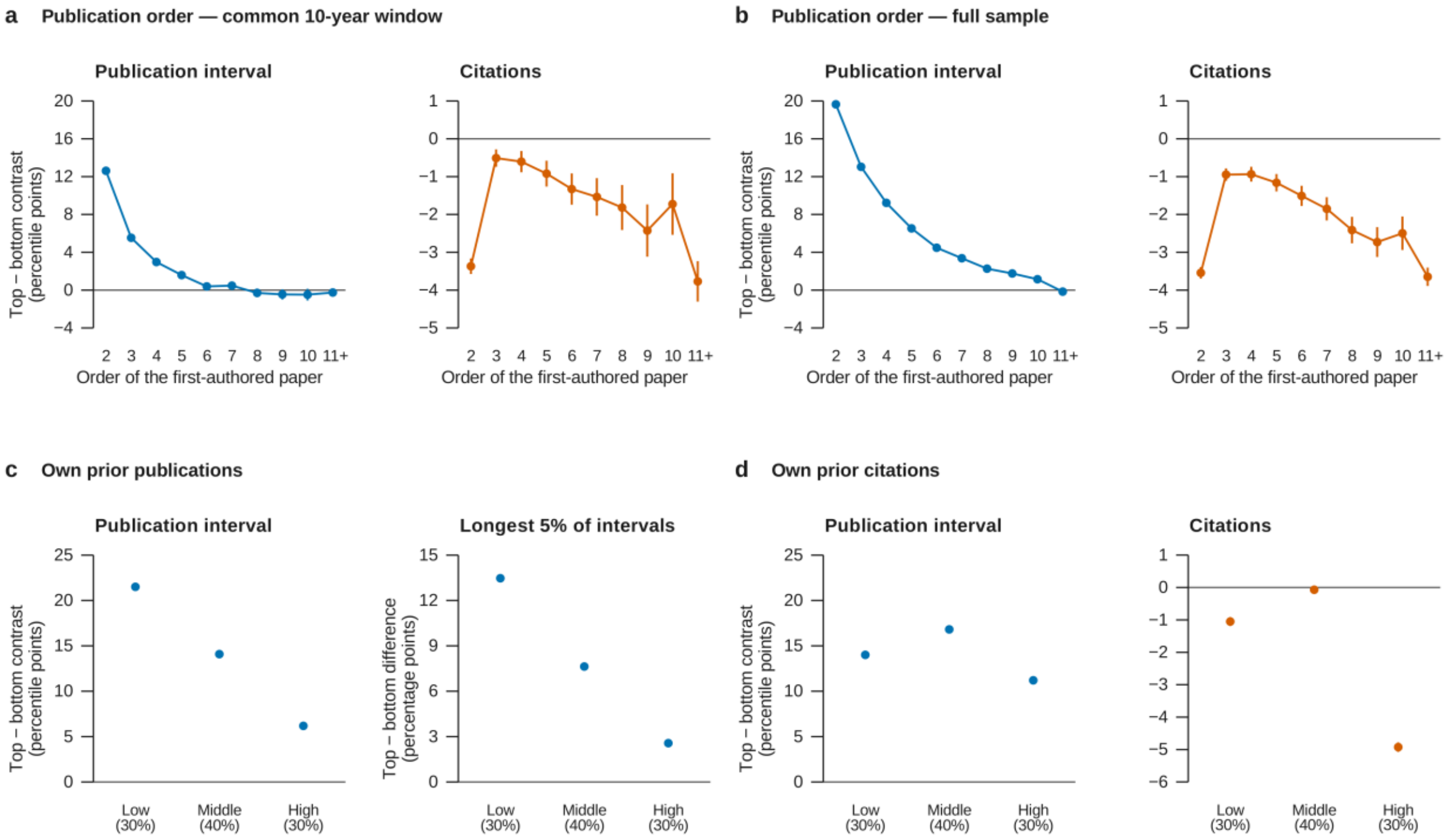

**Fig. 4 | Researchers’ publication experience is associated with smaller time penalties and recognition with larger citation penalties.** **a**,**b**, Differences between the top and bottom pivot deciles in the percentiles of the publication interval (left) and of citations (right) by the order of the first-authored paper (2, second; 11+, eleventh or later), for the first ten years of researchers who debuted by 2014 (**a**; 7,827,130 eligible papers) and for the full baseline sample (**b**). **c**, Differences in the percentile of the interval (left) and in the probability that the interval is among the longest 5% of its field and year (right, percentage points) by the researcher’s prior publications, the number of papers published as first or corresponding author up to the year before publication. **d**, Differences in the percentiles of the interval (left) and of citations (right) by the researcher’s prior citations, the citations to those papers up to the year before publication. In **c** and **d**, prior publications and citations are ranked within field and publication year, and groups are divided at the 30th and 70th percentiles of eligible papers (shares in parentheses). Estimates come from models in which pivot deciles are interacted with publication order or with the groups, with researcher and field × publication-year fixed effects. Models in **c** and **d** control for the logarithm of the number of authors, and models of citations in **d** also for career age. Panels **b–d** use 15,419,430 papers by 2,923,760 researchers. Error bars, 95% confidence intervals based on standard errors clustered by researcher; most are narrower than the markers. Selected estimates are given in Supplementary Table 12.

# Supplementary Information

# The time penalty of changing research direction

Hyoung Sun Yoo, Ye Lim Jung, Donggyu Kim, Chul Lee, Seung-Pyo Jun

## Supplementary Notes

### Supplementary Note 1 | Sample construction

**Linking the two sources.** From Web of Science we retained papers of document type Article. From OpenAlex we retained works of type ‘article’ whose Crossref type is ‘journal-article’ and which are not flagged as retracted. Papers were matched on the DOI. When the main DOI field of a Web of Science record was empty, we used the Crossref DOI recorded for that paper. This gave 36,383,064 papers.

**Author identifiers.** A small number of OpenAlex author identifiers appear to combine the papers of several people. Among researchers who debuted between 1971 and 2020 and had at least two first-authored papers, we removed one placeholder identifier (A9999999999) and then applied three rules in turn, each computed on the data left by the previous one. First, we excluded researchers whose number of first-authored papers was above the 99.9th percentile across researchers. Second, we excluded researchers with any paper for which the number of prior publications as first or corresponding author was above the 99.9th percentile across papers. Third, we excluded researchers with any paper for which their own career age, or that of a corresponding author other than themselves, was above the respective 99th percentile across papers. Each rule removed all papers of the researchers concerned. After the three rules, 24,371,988 papers by 4,559,512 researchers remained.

**Complete and ordered records.** The pivot compares a paper with all earlier first-authored papers, so a paper without topics leaves the earlier profile incomplete. We therefore excluded 37,635 researchers with at least one such paper (273,556 papers). Two first-authored papers with the same publication date cannot be ordered and would be separated by an interval of zero. We therefore also excluded 277,506 researchers with such papers (3,114,020 papers). The assembled data contain 20,984,412 papers by 4,244,371 researchers.

**Estimation samples.** Pivots and preceding intervals exist from the second first-authored paper on, which gives 16,740,041 eligible papers. A comparison within researchers requires at least two eligible papers by the same researcher, so the 1,320,611 researchers with exactly two first-authored papers, who have one eligible paper each, do not enter the models. The baseline sample therefore contains 15,419,430 papers by 2,923,760 researchers. The Poisson model also leaves out groups in which all papers have zero citations and uses 15,219,079 papers by 2,841,035 researchers. Supplementary Table 2 lists the samples of all analyses.

## Supplementary Note 2 | Worked example of the pivot score

This note works through the pivot scores in Fig. 1a. The hypothetical researcher has four first-authored papers. Topics T1, T2 and T3 belong to subfield A1a and topics T4 and T5 to subfield A1b, and both subfields are part of field A1 in domain A. Topics T6 to T9 belong to domain B.

**Topics and weights.** For each paper, $\mathbf{x}$ marks its own topics and $\mathbf{y}$ counts the topics of all earlier papers. The weight of a pair of topics in the matrix $\mathbf{S}$ is the number of hierarchy levels that they share, divided by four. It is 1 for the same topic, 0.75 for topics in the same subfield, 0.5 for topics in the same field, 0.25 for topics in the same domain and 0 for topics in different domains.

**Paper 3.** Paper 3 has topics T4 and T5. In Papers 1 and 2, topics T1 and T2 appeared twice each, and T3 and T4 once each. Topic T4 is itself one of the earlier topics (weight 1) and lies in the same field as the five earlier occurrences of T1, T2 and T3 (weight 0.5), so it contributes $1 + 5 \times 0.5 = 3.5$. Topic T5 lies in the same subfield as T4 (weight 0.75) and in the same field as the others, and contributes $0.75 + 5 \times 0.5 = 3.25$. Together they give $\mathbf{x}^{T}\mathbf{S}\mathbf{y} = 6.75$. The similarity divides this value by the lengths of the two vectors, measured with the same weights. For Paper 3, $\mathbf{x}^{T}\mathbf{S}\mathbf{x} = 1 + 1 + 2 \times 0.75 = 3.5$, and for the earlier papers $\mathbf{y}^{T}\mathbf{S}\mathbf{y} = 27$. The similarity is therefore $6.75 / \sqrt{(3.5 \times 27)} = 0.694$, and the pivot score is $1 - 0.694 = 0.306$.

**Paper 4.** Paper 4 has topics T7, T8 and T9, which all lie in domain B, whereas all earlier topics lie in domain A. Every weight between the two sets of topics is 0, so the similarity is 0 and the pivot score is 1.000.

**What the hierarchy adds.** Ordinary cosine similarity treats distinct topics as orthogonal dimensions, so only exact matches contribute to the dot product. For Paper 3 it finds one shared topic, T4, and gives a similarity of $1 / \sqrt{(2 \times 10)} = 0.224$ and a pivot of 0.776. The hierarchy also takes into account that T5 is close to the earlier topics and that T4 lies in their field, and therefore places Paper 3 closer to the previous work. The table gives the values for each paper.

| Paper | Topics of the paper (x) | Topic counts in earlier papers (y) | $\mathbf{x}^{T}\mathbf{S}\mathbf{y}$ | $\mathbf{x}^{T}\mathbf{S}\mathbf{x}$ | $\mathbf{y}^{T}\mathbf{S}\mathbf{y}$ | Similarity | Pivot |
| --- | --- | --- | --- | --- | --- | --- | --- |
| Paper 2 | T1, T2, T4 | T1 × 1, T2 × 1, T3 × 1 | 6.50 | 6.50 | 7.50 | 0.931 | 0.069 |
| Paper 3 | T4, T5 | T1 × 2, T2 × 2, T3 × 1, T4 × 1 | 6.75 | 3.50 | 27.00 | 0.694 | 0.306 |
| Paper 4 | T7, T8, T9 | T1 × 2, T2 × 2, T3 × 1, T4 × 2, T5 × 1 | 0.00 | 6.50 | 44.00 | 0.000 | 1.000 |

# Supplementary Figures

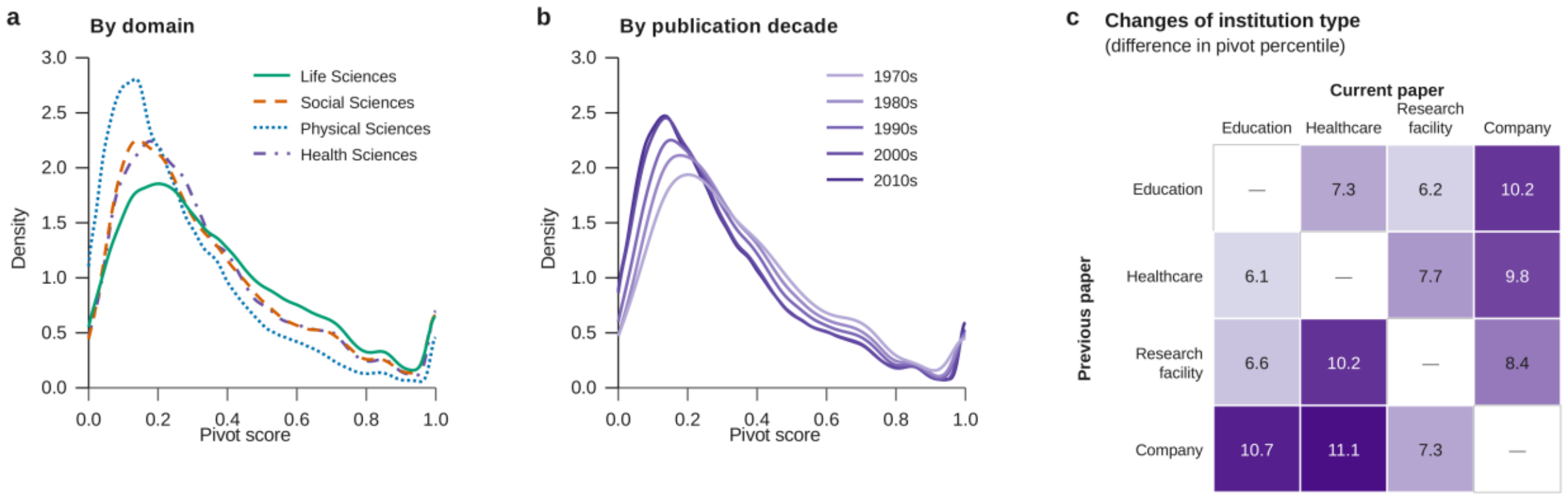

**Supplementary Fig. 1 | Distribution of pivot scores and pivots across institution types.** **a**,**b**, Kernel densities of the pivot score among eligible papers by domain (**a**) and by publication decade (**b**; 1970s to 2010s). **c**, Difference in pivot percentile between papers written after a change of institution type (type on the previous paper in rows, type on the current paper in columns) and papers without such a change, estimated with field × publication-year fixed effects among 13,829,611 papers with known institution types. Darker cells denote larger differences. Selected estimates are given in Supplementary Table 5.

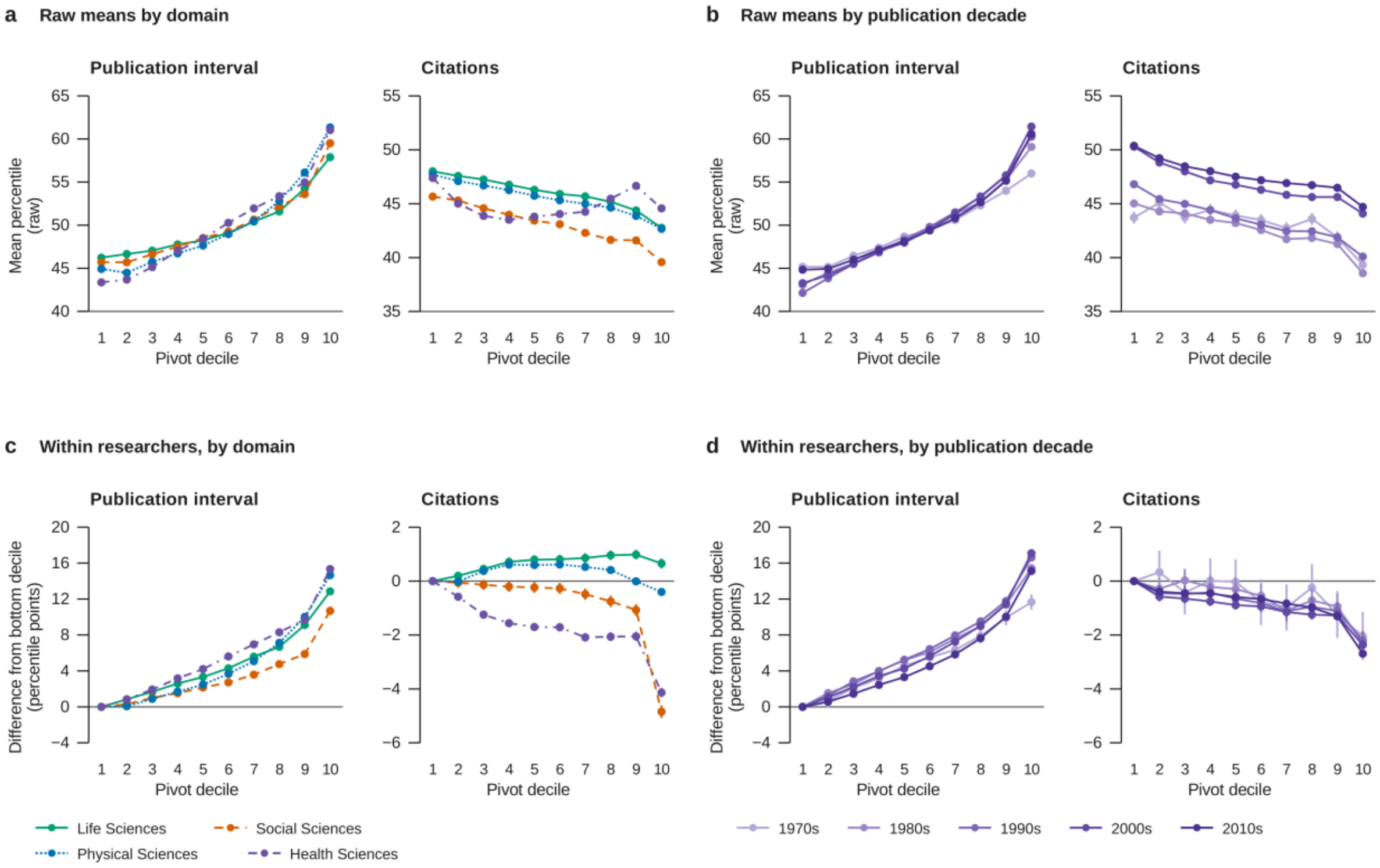

**Supplementary Fig. 2 | Time and citation penalties by domain and decade.** **a**,**b**, Average percentiles of the publication interval (left) and of citations (right) by pivot decile, by domain (**a**) and by publication decade (**b**), without researcher or field × publication-year fixed effects. **c**,**d**, Differences from the bottom pivot decile among papers by the same researcher, from one model per outcome in which pivot deciles are interacted with domains (**c**) or decades (**d**), with researcher and field × publication-year fixed effects. Panels **a,b** draw on the 16,740,041 eligible papers; panels **c,d** use the 15,419,430 papers in the baseline sample. Percentiles are defined within field and publication year. Error bars, 95% confidence intervals based on the standard error of the mean (**a**,**b**) or on standard errors clustered by researcher (**c**,**d**); most are narrower than the markers. Selected estimates are given in Supplementary Table 7.

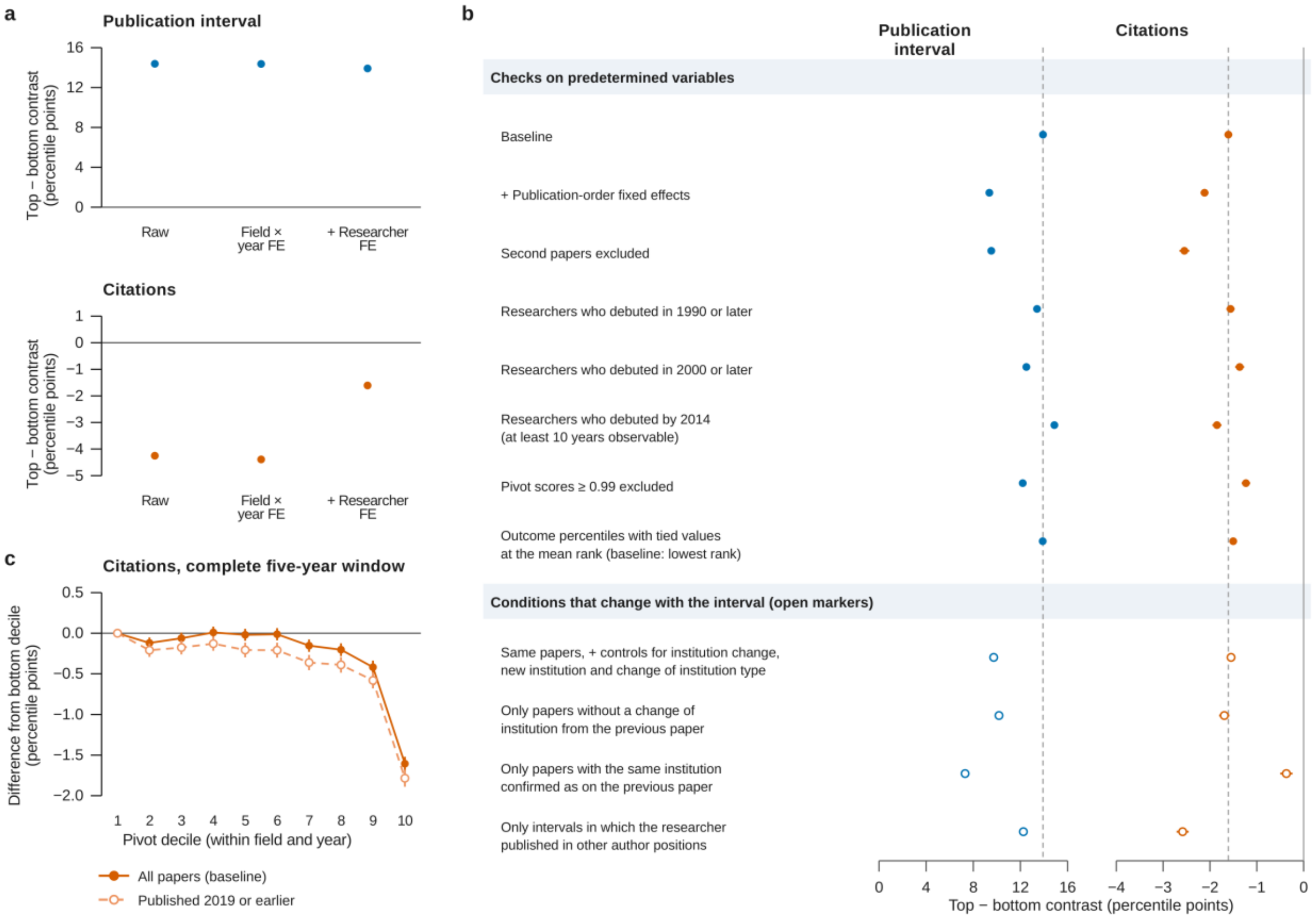

**Supplementary Fig. 3 | Same-sample comparison and robustness.** **a**, Differences between the top and bottom pivot deciles in the percentiles of the publication interval (top) and of citations (bottom) for the same 15,419,430 papers without fixed effects (Raw), with field × publication-year fixed effects and with researcher fixed effects added (the baseline model). **b**, The same differences in twelve specifications. Filled markers show the baseline and checks on characteristics that are fixed before the interval begins or on the measures: publication-order fixed effects; second papers excluded; researchers who debuted in 1990 or later, in 2000 or later, and by 2014; pivot scores of 0.99 or more excluded; and tied outcomes given their average rank. Open markers show checks on circumstances that can change with the interval: controls for a change of institution, a new institution and a change of institution type; papers without a recorded change of institution; papers for which the same institution is confirmed; and papers for which the researcher published in another author position between the preceding and focal first-authored papers. Dashed lines mark the baseline estimates. **c**, Differences from the bottom pivot decile in the citation percentile for all papers and for papers published in 2019 or earlier, which have a complete five-year citation window (9,981,764 papers by 2,129,430 researchers). Error bars, 95% confidence intervals based on standard errors clustered by researcher; most are narrower than the markers. Values and sample sizes are given in Supplementary Table 9.

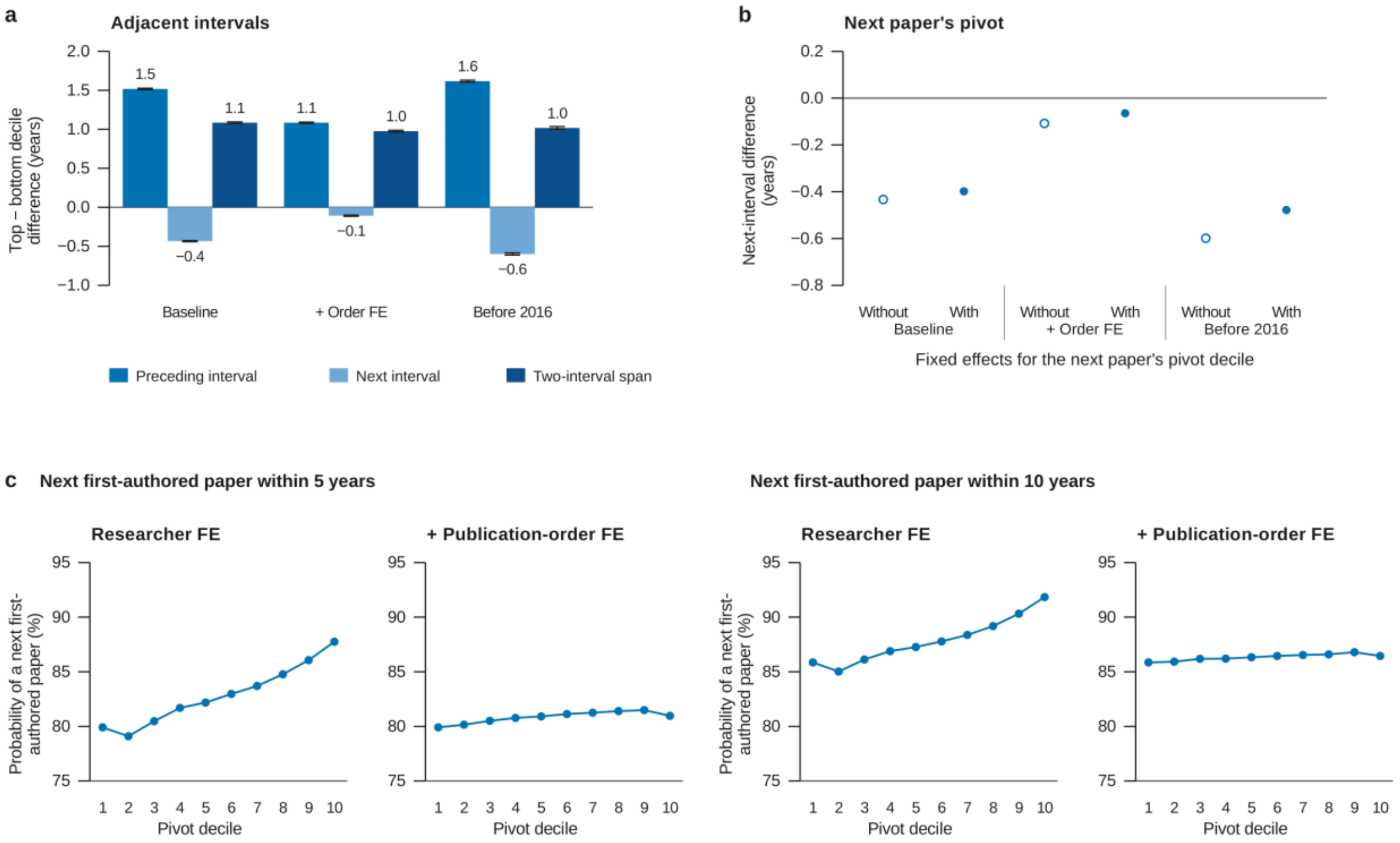

**Supplementary Fig. 4 | Preceding and next intervals and later publication.** **a**, Differences between the top and bottom pivot deciles in the preceding interval, the next interval and their sum (two-interval span), in years, in the baseline model, with publication-order fixed effects added (+ Order FE) and for papers published before 2016 with at least nine years of potential follow-up. The sample is papers with an observed next first-authored paper (11,680,438 papers; before 2016, 5,669,281 papers). **b**, Difference in the next interval without (open markers) and with (filled markers) fixed effects for the pivot decile of the next paper, in the same three specifications. **c**, Probability of a next first-authored paper within five years (left pair; papers published by June 2020, 10,415,586 papers by 2,208,253 researchers) and within ten years (right pair; papers published by June 2015, 6,457,019 papers by 1,465,292 researchers), by pivot decile, with researcher fixed effects and with publication-order fixed effects added. The probabilities are the share in the bottom decile plus the differences estimated with a linear probability model. All models include researcher and field × publication-year fixed effects. Error bars, 95% confidence intervals based on standard errors clustered by researcher; most are narrower than the markers. Selected estimates are given in Supplementary Table 8.

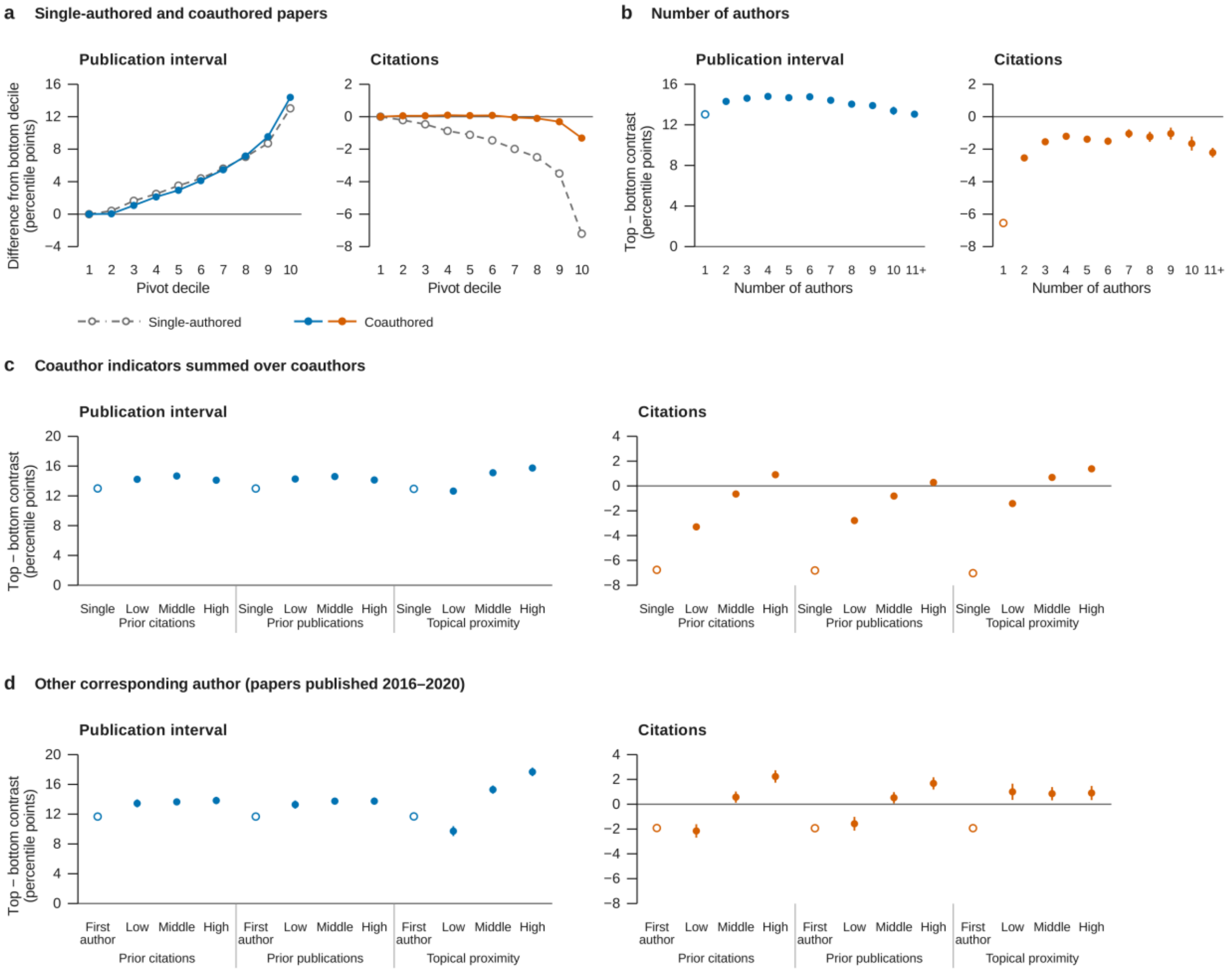

**Supplementary Fig. 5 | Collaboration, number of authors and further indicators of coauthors.** **a**, Differences from the bottom pivot decile in the percentiles of the publication interval (left) and of citations (right) for single-authored and coauthored papers. **b**, Differences between the top and bottom pivot deciles by the number of authors (1 to 10, and 11 or more; open markers, single-authored papers). **c**, The same differences for single-authored papers (Single, open markers) and for coauthored papers grouped by the sums over all coauthors of prior citations, prior publications and topical proximity, divided at the 30th and 70th percentiles. **d**, The same differences for papers whose first author is a corresponding author (First author, open markers) and for papers with another corresponding author, grouped by that corresponding author’s prior citations, prior publications and topical proximity (2,539,625 papers published in 2016–2020; 2,469,353 papers for topical proximity). Estimates come from one model per characteristic and outcome, as in Fig. 3. Models of the interval control for the first author’s own prior citations, and models of citations also for career age. Panels **a–c** use 15,419,430 papers. Error bars, 95% confidence intervals based on standard errors clustered by researcher; most are narrower than the markers. Selected estimates are given in Supplementary Tables 10 and 11.

# Supplementary Tables

## Supplementary Table 1 | Variables

| Variable | Definition | Unit / range |
| --- | --- | --- |
| **Pivot and outcomes** | | |
| Pivot score | 1 − soft cosine similarity between the topics of the focal paper (binary vector of its OpenAlex topics) and the topic counts of the researcher’s earlier first-authored papers. Two topics are weighted by the number of levels of the topic–subfield–field–domain hierarchy they share, divided by 4. | 0–1 |
| Pivot percentile; pivot decile | Minimum-rank percentile of the pivot score within field × publication year; decile = $\min(10, \lfloor \text{percentile} / 10 \rfloor + 1)$. | 0–100; 1–10 |
| Publication interval | Time since the researcher’s previous first-authored paper (days / 365.25). | Years |
| Interval percentile | Minimum-rank percentile of the publication interval within field × publication year. Positive contrasts = longer intervals. | 0–100 |
| Longest 5% of intervals | Indicator that the interval is among the longest 5% of its field × publication year. | 0/1 |
| Citations | Web of Science citations received in the publication year and the next five years, self-citations included. | Count |
| Citation percentile | Minimum-rank percentile of citations within field × publication year. Negative contrasts = lower citation ranks. | 0–100 |
| **Researcher** | | |
| Publication order | Order of the paper among the researcher’s first-authored papers (2nd, …, 10th, 11th or later). | Integer |
| Career age | Years from the researcher’s first first-authored paper to the focal paper. Used only as a control in citation models, because it contains the current interval. | Years |
| Own prior publications; own prior citations | Field × year percentiles of the researcher’s cumulative number of first- or corresponding-author papers, and of the citations to them, up to the year before publication. | 0–1 |
| Prior topic diversity | Each earlier first- or corresponding-author paper contributes unit weight, split equally among its topics. For this cumulative portfolio, concentration is the sum of squared category shares at each level (topic, subfield, field and domain). Diversity is 1 minus the mean of the four concentrations, ranked within field and publication year. | 0–1 |
| Researcher groups | Own prior publications, own prior citations and prior topic diversity: low (bottom 30%), middle (40%) and high (top 30%) of eligible papers. | — |
| Change of institution; new institution | The first institution listed for the first author in OpenAlex differs from that on the previous first-authored paper, or is new to the researcher’s first-authored record, respectively. | 0/1 |
| Change of institution type; new institution type | The same for the OpenAlex type of that institution (education, healthcare, research facility, company, and government, nonprofit or funder). | 0/1 |
| **Collaboration and coauthors** | | |
| Coauthored paper; number of authors | Paper with two or more authors; number of authors (logarithm when used as a control). | 0/1; count |
| Coauthor indicators | Built from each coauthor’s first- or corresponding-author papers published up to the year before the focal paper. Highest = the largest value among the coauthors; sum = the total over the coauthors. Single-authored papers form a separate group; coauthored papers are cut at the 30th and 70th percentiles of each indicator among coauthored papers (low, middle, high). | — |
| Prior citations (highest; sum) | Citations to those papers, ranked as a field × year percentile. | 0–1 |
| Prior publications (highest; sum) | Number of those papers, ranked as a field × year percentile. | 0–1 |
| Topical proximity (highest; sum) | Soft cosine similarity between the topics of those papers and the topics of the focal paper (0 for a coauthor without such papers). | 0–1; sum ≥ 0 |

| Variable | Definition | Unit / range |
| --- | --- | --- |
| **Corresponding author and funding** | | |
| Separate corresponding author | 1 if a corresponding author is recorded and the first author is not a corresponding author; 0 if the first author is a corresponding author; missing if no corresponding author is recorded. Analysed for papers published in 2016–2020. | 0/1 |
| Other corresponding author’s prior citations, prior publications and topical proximity | As for coauthors, using the first corresponding author listed in OpenAlex other than the first author. The reference group has the first author as a corresponding author. The other papers are split at each indicator’s 30th and 70th percentiles. | 0–1 |
| Funding record | Funding information is recorded for the paper in OpenAlex. Analysed for papers published in 2018–2020. ‘No record’ means that no funding information is recorded. | 0/1 |
| **Field** | | |
| Field; domain | Field (26) and domain (4) of the first OpenAlex topic for classification. All assigned topics enter the pivot score. | Category |

# Supplementary Table 2 | Sample construction

Exclusions are made at the researcher level.

**Construction steps**

| Step | Papers | Researchers |
| --- | --- | --- |
| Web of Science papers linked to OpenAlex by DOI (both collected in June 2025) | 36,383,064 | — |
| First-authored papers of researchers whose first first-authored paper appeared in 1971–2020 and who have two or more first-authored papers (after excluding a placeholder author ID and outlier author IDs; Supplementary Note 1) | 24,371,988 | 4,559,512 |
| Excluded: researchers with a first-authored paper without topics | −273,556 | −37,635 |
| Excluded: researchers with two first-authored papers on the same date | −3,114,020 | −277,506 |
| Assembled data | 20,984,412 | 4,244,371 |
| Eligible papers (second and later first-authored papers, with the pivot and outcomes defined) | 16,740,041 | 4,244,371 |
| Baseline estimation sample (researcher fixed-effect singletons removed) | 15,419,430 | 2,923,760 |

**Analysis samples**

| Sample | Papers | Researchers |
| --- | --- | --- |
| Baseline estimation sample | 15,419,430 | 2,923,760 |
| Citation counts after excluding fixed-effect groups with zero citations throughout | 15,219,079 | 2,841,035 |
| Papers with an observed next first-authored paper | 11,680,438 | 2,108,528 |
| Five-year follow-up for papers published by June 2020 | 10,415,586 | 2,208,253 |
| Ten-year follow-up for papers published by June 2015 | 6,457,019 | 1,465,292 |
| Papers published by the end of 2019 with a complete five-year citation window | 9,981,764 | 2,129,430 |
| Papers published in 2016–2020, when corresponding-author records are relatively complete | 2,539,625 | — |
| Papers published in 2018–2020, when funding records are relatively complete | 2,057,285 | — |
| Eligible papers in the first ten years of researchers whose estimated debut year was 2014 or earlier | 7,827,130 | — |

## Supplementary Table 3 | Descriptive statistics

Assembled data: 20,984,412 papers by 4,244,371 researchers, unless stated.

**Continuous variables**

| Variable | N (non-missing) | Minimum | Median | Maximum | Mean | SD |
|---|---|---|---|---|---|---|
| Pivot score | 16,740,041 | 0.000 | 0.250 | 1.000 | 0.312 | 0.237 |
| Publication interval (years) | 16,740,041 | 0.003 | 1.125 | 37.747 | 2.234 | 3.295 |
| Prior topic diversity (before ranking) | 16,841,466 | 0.000 | 0.556 | 0.901 | 0.541 | 0.156 |

**Count variables**

| Variable | Mean | Median | Maximum | Share zero |
|---|---|---|---|---|
| Citations (five-year window) | 8.99 | 4 | 20,298 | 16.0% |
| Number of authors | 5.03 | 4 | 5,479 | 0.0% |
| Own prior publications | 4.03 | 2 | 78 | 23.3% |
| Own prior citations | 35.42 | 3 | 80,791 | 38.1% |

**Binary variables**

| Variable | N (non-missing) | N (= 1) | Share |
|---|---|---|---|
| Coauthored paper | 20,984,412 | 18,983,569 | 90.5% |
| Separate corresponding author (eligible papers, 2016–2020) | 3,471,794 | 1,525,648 | 43.9% |
| Funding record (eligible papers, 2018–2020) | 2,971,644 | 1,362,884 | 45.9% |

Corresponding-author and funding records are shown for the eligible papers of the years analysed.

**First-authored papers per researcher**

| Papers | Researchers | Share |
|---|---|---|
| 2 | 1,320,611 | 31.1% |
| 3 | 815,232 | 19.2% |
| 4 | 547,249 | 12.9% |
| 5 | 379,305 | 8.9% |
| 6–10 | 823,692 | 19.4% |
| 11–20 | 303,749 | 7.2% |
| 21 or more | 54,533 | 1.3% |

**First-authored papers by publication decade**

| Decade | Papers |
|---|---|
| 1970s | 293,977 |
| 1980s | 805,394 |
| 1990s | 1,380,550 |
| 2000s | 3,741,485 |
| 2010s | 9,012,287 |
| 2020–2025 | 5,750,719 |

# Supplementary Table 4 | Model specifications

R and FY denote researcher and field × publication-year fixed effects. D denotes pivot decile within field and year (bottom decile as reference). Order refers to first-author publication order. PPML denotes Poisson pseudo-maximum likelihood and LPM a linear probability model. Prior citations and career age refer to the first author. *Age enters citation models only. Standard errors are clustered by researcher. Counts are estimation samples unless stated.

| Figure | Analysis | Outcome | Sample (papers) | Fixed effects and interactions | Controls |
| --- | --- | --- | --- | --- | --- |
| Fig. 1b | Publication order | Pivot percentile | Eligible (16,740,041) | None for means, FY for differences | None |
| Fig. 1c,d / Supp. Fig. 1c | Researcher traits and mobility | Pivot percentile | Eligible, known affiliations for mobility | FY | None |
| Fig. 2a,b | Baseline | Interval and citation percentiles | Baseline (15,419,430) | R + FY | None |
| Fig. 2b (note) | Expected citations | Citation count (PPML) | 15,219,079 | R + FY | None |
| Fig. 2c / Supp. Fig. 2c,d | Fields, domains and decades | Interval and citation percentiles | Baseline | R + FY, D × field, domain or decade | None |
| Supp. Fig. 2a,b | Means by domain and decade | Interval and citation percentiles | Eligible (16,740,041) | None | None |
| Fig. 2d | Elapsed time | Interval (years) | Baseline | R + FY, with or without order | None |
| Fig. 2e | Longest 5% of intervals | Indicator (LPM) | Baseline | R + FY | None |
| Fig. 2f / Supp. Fig. 4a,b | Adjacent intervals | Preceding, next and combined intervals (years) | Next first-authored paper observed (11,680,438) | R + FY, also with order or next D or both | None |
| Supp. Fig. 3a | Same sample | Interval and citation percentiles | Baseline | None, FY alone, R + FY | None |
| Supp. Fig. 3b | Robustness | Interval and citation percentiles | Varies by check (Supp. Table 9) | R + FY, plus order in one check | Mobility indicators in one check only |
| Supp. Fig. 3c | Full citation window | Citation percentile | Through 2019 (9,981,764) | R + FY | None |
| Supp. Fig. 4c | Fixed windows | Another first-authored paper within 5 or 10 years (LPM) | By June 2020 (10,415,586) or June 2015 (6,457,019) | R + FY, with or without order | None |
| Fig. 3a–c / Supp. Fig. 5a–c | Collaboration, team size and coauthors | Interval and citation percentiles | Baseline | R + FY, D × group | Prior citations, age* |
| Fig. 3d | Recorded funding | Interval and citation percentiles | 2018–2020 (2,057,285) | R + FY, D × group | Prior citations, log(team size), age* |
| Supp. Fig. 5d | Other corresponding author | Interval and citation percentiles | Recorded, 2016–2020 (2,539,625, proximity 2,469,353) | R + FY, D × group | Prior citations, age* |
| Fig. 4a,b | Publication order | Interval and citation percentiles | First 10 years, debut by 2014 (a, 7,827,130 eligible) or baseline (b) | R + FY, D × order | None |
| Fig. 4c,d | Own prior publications and citations | Interval percentile, longest 5% (c, LPM), citation percentile (d) | Baseline | R + FY, D × group | log(team size), age* |

# Supplementary Table 5 | Who pivots

Outcome: pivot percentile (0–100). Field × year fixed effects only (no researcher fixed effects). Eligible sample: 16,740,041 papers by 4,244,371 researchers. Mean: raw mean, with a 95% confidence interval from the standard error of the mean.

**Publication order (Fig. 1b)**

| Order of the first-authored paper | Papers | Mean pivot percentile | Adjusted difference from the 2nd paper |
| --- | --- | --- | --- |
| 2nd | 4,244,371 | 55.92 (55.89 to 55.95) | reference |
| 3rd | 2,923,760 | 50.64 (50.61 to 50.67) | −5.51 (−5.55 to −5.47) |
| 4th | 2,108,528 | 48.65 (48.61 to 48.69) | −7.66 (−7.70 to −7.62) |
| 5th | 1,561,279 | 47.72 (47.68 to 47.77) | −8.70 (−8.75 to −8.65) |
| 6th | 1,181,974 | 47.21 (47.16 to 47.26) | −9.31 (−9.36 to −9.25) |
| 7th | 909,437 | 46.85 (46.79 to 46.90) | −9.75 (−9.81 to −9.69) |
| 8th | 709,891 | 46.54 (46.48 to 46.61) | −10.12 (−10.19 to −10.05) |
| 9th | 560,110 | 46.30 (46.23 to 46.37) | −10.43 (−10.51 to −10.35) |
| 10th | 446,027 | 46.09 (46.01 to 46.17) | −10.70 (−10.78 to −10.61) |
| 11th or later | 2,094,664 | 45.40 (45.36 to 45.43) | −11.65 (−11.74 to −11.55) |

**Researcher characteristics (Fig. 1c)**

| Characteristic and group | Papers | Mean pivot percentile | Adjusted difference from the low group |
| --- | --- | --- | --- |
| **Own prior publications** | | | |
| Low (bottom 30%) | 5,024,754 | 53.19 (53.16 to 53.21) | reference |
| Middle (40%) | 6,689,449 | 49.87 (49.85 to 49.89) | −3.57 (−3.61 to −3.53) |
| High (top 30%) | 5,025,838 | 46.69 (46.67 to 46.72) | −6.71 (−6.77 to −6.65) |
| **Own prior citations** | | | |
| Low (bottom 30%) | 5,022,051 | 50.54 (50.52 to 50.57) | reference |
| Middle (40%) | 6,695,541 | 50.24 (50.22 to 50.26) | −0.31 (−0.35 to −0.27) |
| High (top 30%) | 5,022,449 | 48.84 (48.81 to 48.86) | −1.72 (−1.77 to −1.66) |
| **Prior topic diversity** | | | |
| Low (bottom 30%) | 4,998,639 | 41.62 (41.59 to 41.64) | reference |
| Middle (40%) | 6,696,742 | 47.80 (47.78 to 47.82) | 6.20 (6.15 to 6.24) |
| High (top 30%) | 5,044,660 | 60.93 (60.91 to 60.95) | 19.32 (19.27 to 19.38) |

Groups: bottom 30%, middle 40% and top 30% of eligible papers; papers whose first author has no prior citations (22.6% of eligible papers) are in the low group of own prior citations.

# Supplementary Table 5 | Who pivots (continued)

## Mobility (Fig. 1d)

| Paper written at | Papers | Mean pivot percentile | Adjusted difference |
| --- | --- | --- | --- |
| **Institution compared with the previous paper** | | | |
| Different institution | 5,477,709 | 56.06 (56.03 to 56.08) | 10.92 (10.89 to 10.96) |
| Same institution (reference) | 8,515,590 | 45.31 (45.29 to 45.33) | reference |
| **Institution compared with all earlier papers** | | | |
| New institution | 4,554,100 | 58.60 (58.57 to 58.63) | 13.38 (13.34 to 13.42) |
| Institution seen before (reference) | 10,089,246 | 45.40 (45.38 to 45.41) | reference |
| **Institution type compared with the previous paper** | | | |
| Different type | 2,647,674 | 54.36 (54.32 to 54.39) | 6.15 (6.10 to 6.20) |
| Same type (reference) | 11,181,937 | 48.39 (48.37 to 48.40) | reference |
| **Institution type compared with all earlier papers** | | | |
| New type | 1,669,158 | 57.33 (57.28 to 57.37) | 9.04 (8.99 to 9.09) |
| Type seen before (reference) | 12,833,823 | 48.50 (48.48 to 48.51) | reference |

Papers with an unknown institution or institution type are excluded for the corresponding comparison.

## Changes of institution type (Supplementary Fig. 1c)

| Previous paper → current paper | Papers | Mean pivot percentile | Adjusted difference from no change of type |
| --- | --- | --- | --- |
| Education → healthcare | 408,182 | 55.23 (55.14 to 55.32) | 7.29 (7.19 to 7.38) |
| Education → research facility | 389,767 | 54.57 (54.48 to 54.66) | 6.19 (6.10 to 6.29) |
| Education → company | 85,977 | 58.40 (58.21 to 58.60) | 10.17 (9.97 to 10.37) |
| Healthcare → education | 371,287 | 54.12 (54.03 to 54.22) | 6.08 (5.98 to 6.18) |
| Healthcare → research facility | 27,970 | 55.72 (55.37 to 56.06) | 7.67 (7.31 to 8.03) |
| Healthcare → company | 7,362 | 57.77 (57.11 to 58.43) | 9.78 (9.11 to 10.45) |
| Research facility → education | 366,871 | 54.97 (54.87 to 55.06) | 6.58 (6.48 to 6.68) |
| Research facility → healthcare | 29,954 | 58.16 (57.83 to 58.49) | 10.23 (9.88 to 10.58) |
| Research facility → company | 12,022 | 56.62 (56.11 to 57.12) | 8.44 (7.93 to 8.96) |
| Company → education | 62,294 | 59.02 (58.79 to 59.25) | 10.72 (10.48 to 10.95) |
| Company → healthcare | 6,599 | 59.00 (58.28 to 59.72) | 11.10 (10.36 to 11.83) |
| Company → research facility | 9,860 | 55.50 (54.94 to 56.07) | 7.31 (6.73 to 7.88) |
| No change of institution type (reference) | 11,181,937 | 48.39 (48.37 to 48.40) | reference |

The model also includes changes to or from government, nonprofit and funder institutions, which are not shown; 13,829,611 papers with known institution types.

## Supplementary Table 6 | Results by pivot decile

Estimates (95% confidence intervals) are differences from the bottom pivot decile except for the probability shown in the last column of the first panel. Models include researcher and field × year fixed effects. The percentile, interval and probability models use 15,419,430 papers by 2,923,760 researchers. The Poisson model uses 15,219,079 papers by 2,841,035 researchers.

**Publication intervals (Fig. 2a,d,e)**

| Pivot decile | Interval percentile | Interval (years) | Interval (years), order adjusted | Probability of longest 5% (%) |
| --- | --- | --- | --- | --- |
| 1 | reference | reference | reference | 1.46 |
| 2 | 0.41<br>(0.35 to 0.48) | 0.033<br>(0.028 to 0.038) | 0.093<br>(0.089 to 0.098) | 1.53<br>(1.49 to 1.56) |
| 3 | 1.29<br>(1.22 to 1.35) | 0.114<br>(0.109 to 0.120) | 0.101<br>(0.096 to 0.106) | 1.83<br>(1.80 to 1.87) |
| 4 | 2.17<br>(2.10 to 2.24) | 0.203<br>(0.197 to 0.208) | 0.123<br>(0.117 to 0.128) | 2.22<br>(2.18 to 2.25) |
| 5 | 2.98<br>(2.91 to 3.05) | 0.286<br>(0.280 to 0.292) | 0.171<br>(0.165 to 0.176) | 2.57<br>(2.53 to 2.61) |
| 6 | 4.10<br>(4.03 to 4.17) | 0.403<br>(0.397 to 0.409) | 0.239<br>(0.233 to 0.245) | 3.08<br>(3.04 to 3.12) |
| 7 | 5.39<br>(5.32 to 5.46) | 0.551<br>(0.545 to 0.558) | 0.338<br>(0.332 to 0.344) | 3.78<br>(3.74 to 3.82) |
| 8 | 6.98<br>(6.91 to 7.06) | 0.731<br>(0.724 to 0.738) | 0.451<br>(0.445 to 0.458) | 4.67<br>(4.62 to 4.71) |
| 9 | 9.21<br>(9.14 to 9.28) | 1.011<br>(1.004 to 1.018) | 0.644<br>(0.637 to 0.651) | 6.14<br>(6.09 to 6.19) |
| 10 | 13.92<br>(13.84 to 13.99) | 1.723<br>(1.715 to 1.732) | 1.204<br>(1.196 to 1.212) | 10.08<br>(10.02 to 10.14) |

**Citations (Fig. 2b)**

| Pivot decile | Citation percentile | Expected citations, change (%) |
| --- | --- | --- |
| 1 | reference | reference |
| 2 | −0.12 (−0.19 to −0.05) | 0.40 (−0.25 to 1.04) |
| 3 | −0.06 (−0.13 to 0.01) | 1.06 (0.35 to 1.78) |
| 4 | 0.01 (−0.06 to 0.08) | 1.72 (1.00 to 2.45) |
| 5 | −0.02 (−0.09 to 0.05) | 2.27 (1.57 to 2.97) |
| 6 | −0.01 (−0.09 to 0.06) | 2.50 (1.81 to 3.20) |
| 7 | −0.15 (−0.23 to −0.08) | 2.73 (2.00 to 3.46) |
| 8 | −0.20 (−0.28 to −0.12) | 2.32 (1.58 to 3.07) |
| 9 | −0.42 (−0.50 to −0.34) | 1.69 (0.90 to 2.48) |
| 10 | −1.61 (−1.69 to −1.52) | −2.49 (−3.22 to −1.76) |

The adjusted interval model adds publication-order fixed effects. The probability of being in the longest 5% equals the bottom-decile share (1.46%) plus the estimated linear probability coefficient. The expected citation change is $100 \times (\exp(b) - 1)$, where $b$ is the Poisson coefficient for the decile.

# Supplementary Table 7 | Fields, domains and decades

Top − bottom pivot decile contrasts in percentile points, from one model per outcome with pivot-decile × field (domain, decade) interactions and researcher and field × year fixed effects (15,419,430 papers).

**Fields (Fig. 2c)**

| Domain and field | Papers | Interval contrast | Citation contrast |
| --- | --- | --- | --- |
| **Life Sciences** | | | |
| Agricultural and Biological Sciences | 753,506 | 13.00 (12.65 to 13.35) | 0.19 (−0.18 to 0.55) |
| Biochemistry, Genetics and Molecular Biology | 1,436,000 | 13.21 (12.96 to 13.45) | 0.96 (0.70 to 1.22) |
| Immunology and Microbiology | 245,049 | 12.40 (11.82 to 12.98) | 0.38 (−0.25 to 1.01) |
| Neuroscience | 417,529 | 11.62 (11.18 to 12.07) | 0.95 (0.47 to 1.42) |
| Pharmacology, Toxicology and Pharmaceutics | 77,609 | 12.67 (11.68 to 13.67) | −1.02 (−2.08 to 0.03) |
| **Social Sciences** | | | |
| Arts and Humanities | 176,036 | 10.62 (9.94 to 11.31) | −14.03 (−14.88 to −13.17) |
| Business, Management and Accounting | 204,623 | 10.39 (9.75 to 11.04) | −3.39 (−4.08 to −2.69) |
| Decision Sciences | 110,427 | 10.68 (9.86 to 11.49) | −3.24 (−4.14 to −2.34) |
| Economics, Econometrics and Finance | 258,224 | 10.08 (9.51 to 10.65) | −2.35 (−2.99 to −1.71) |
| Psychology | 436,186 | 10.13 (9.70 to 10.56) | −1.80 (−2.26 to −1.34) |
| Social Sciences | 772,915 | 11.33 (11.00 to 11.66) | −6.13 (−6.50 to −5.76) |
| **Physical Sciences** | | | |
| Chemical Engineering | 97,620 | 14.28 (13.35 to 15.21) | 1.30 (0.35 to 2.26) |
| Chemistry | 565,276 | 14.65 (14.24 to 15.05) | 0.43 (0.01 to 0.84) |
| Computer Science | 460,781 | 13.30 (12.86 to 13.74) | −2.55 (−3.05 to −2.05) |
| Earth and Planetary Sciences | 364,760 | 12.77 (12.25 to 13.28) | −4.37 (−4.90 to −3.83) |
| Energy | 177,442 | 14.76 (14.08 to 15.45) | 2.26 (1.55 to 2.98) |
| Engineering | 2,179,145 | 15.80 (15.59 to 16.01) | −1.09 (−1.32 to −0.87) |
| Environmental Science | 978,658 | 12.80 (12.50 to 13.10) | 0.51 (0.20 to 0.82) |
| Materials Science | 1,053,890 | 16.16 (15.88 to 16.44) | 2.99 (2.70 to 3.29) |
| Mathematics | 324,395 | 10.73 (10.20 to 11.26) | −3.06 (−3.68 to −2.44) |
| Physics and Astronomy | 689,086 | 15.17 (14.80 to 15.54) | −2.43 (−2.83 to −2.04) |
| **Health Sciences** | | | |
| Medicine | 3,243,178 | 15.74 (15.57 to 15.91) | −4.22 (−4.41 to −4.03) |
| Nursing | 84,779 | 13.17 (12.24 to 14.10) | −0.23 (−1.25 to 0.78) |
| Veterinary | 28,819 | 13.09 (11.43 to 14.76) | −4.08 (−5.89 to −2.26) |
| Dentistry | 60,916 | 13.19 (11.99 to 14.40) | −5.51 (−6.83 to −4.19) |
| Health Professions | 222,581 | 12.25 (11.66 to 12.84) | −4.25 (−4.91 to −3.60) |

# Supplementary Table 7 | Fields, domains and decades (continued)

## Raw means in the bottom and top pivot deciles (Supplementary Fig. 2a,b)

| | Interval percentile | | Citation percentile | |
| --- | --- | --- | --- | --- |
| **Group** | **Bottom decile** | **Top decile** | **Bottom decile** | **Top decile** |
| **Domain** | | | | |
| Life Sciences | 46.25 (46.15 to 46.34) | 57.89 (57.78 to 58.00) | 48.00 (47.90 to 48.11) | 42.76 (42.65 to 42.87) |
| Social Sciences | 45.71 (45.60 to 45.83) | 59.51 (59.38 to 59.64) | 45.66 (45.52 to 45.80) | 39.58 (39.44 to 39.72) |
| Physical Sciences | 44.93 (44.87 to 44.99) | 61.36 (61.29 to 61.43) | 47.70 (47.63 to 47.78) | 42.67 (42.59 to 42.74) |
| Health Sciences | 43.38 (43.30 to 43.46) | 61.04 (60.95 to 61.13) | 47.38 (47.28 to 47.48) | 44.57 (44.47 to 44.67) |
| **Publication decade** | | | | |
| 1970s | 45.19 (44.73 to 45.64) | 55.99 (55.51 to 56.48) | 43.71 (43.17 to 44.26) | 39.34 (38.79 to 39.89) |
| 1980s | 43.10 (42.87 to 43.33) | 59.09 (58.83 to 59.34) | 45.03 (44.74 to 45.32) | 38.55 (38.26 to 38.84) |
| 1990s | 42.16 (41.99 to 42.33) | 60.26 (60.06 to 60.45) | 46.81 (46.59 to 47.02) | 40.09 (39.87 to 40.31) |
| 2000s | 43.29 (43.19 to 43.39) | 61.45 (61.34 to 61.56) | 50.29 (50.17 to 50.41) | 44.08 (43.96 to 44.20) |
| 2010s | 44.85 (44.78 to 44.91) | 60.56 (60.49 to 60.63) | 50.36 (50.29 to 50.44) | 44.71 (44.63 to 44.78) |

No fixed effects; 95% confidence intervals from the standard error of the mean.

## Within-researcher contrasts (Supplementary Fig. 2c,d)

| Group | Interval contrast | Citation contrast |
| --- | --- | --- |
| **Domain** | | |
| Life Sciences | 12.85 (12.68 to 13.03) | 0.65 (0.47 to 0.84) |
| Social Sciences | 10.68 (10.47 to 10.90) | −4.84 (−5.08 to −4.61) |
| Physical Sciences | 14.66 (14.54 to 14.78) | −0.40 (−0.53 to −0.28) |
| Health Sciences | 15.34 (15.19 to 15.50) | −4.14 (−4.31 to −3.96) |
| **Publication decade** | | |
| 1970s | 11.66 (10.81 to 12.51) | −2.04 (−2.94 to −1.14) |
| 1980s | 15.42 (14.99 to 15.85) | −2.31 (−2.79 to −1.84) |
| 1990s | 16.64 (16.32 to 16.95) | −2.20 (−2.56 to −1.85) |
| 2000s | 17.11 (16.92 to 17.29) | −2.37 (−2.56 to −2.18) |
| 2010s | 15.13 (15.02 to 15.24) | −2.69 (−2.81 to −2.57) |

Papers published in 2020–2025 are omitted because their citation windows are incomplete.

# Supplementary Table 8 | Adjacent intervals and subsequent publication

The first two panels show top minus bottom pivot decile differences in years. All models include researcher and field × publication-year fixed effects. Parentheses give 95% confidence intervals.

**Preceding and next intervals and their sum (Fig. 2f and Supplementary Fig. 4a)**

| Specification | Preceding ($p$) | Next ($n$) | Sum ($s$) | Remaining (%) | Papers | Researchers |
| --- | --- | --- | --- | --- | --- | --- |
| Baseline | 1.519<br>(1.510 to 1.527) | −0.433<br>(−0.441 to −0.426) | 1.085<br>(1.074 to 1.096) | 71.5%<br>(71.0% to 72.0%) | 11,680,438 | 2,108,528 |
| + Order fixed effects | 1.085<br>(1.077 to 1.094) | −0.108<br>(−0.115 to −0.101) | 0.978<br>(0.967 to 0.988) | 90.1%<br>(89.4% to 90.7%) | 11,680,438 | 2,108,528 |
| Before 2016 | 1.617<br>(1.604 to 1.631) | −0.599<br>(−0.613 to −0.585) | 1.018<br>(1.001 to 1.036) | 63.0%<br>(62.1% to 63.8%) | 5,669,281 | 1,216,947 |

Remaining (%) = $100 \times s/p$, where $s = p + n$. We used the delta method to calculate the 95% confidence interval, deriving $\text{Cov}(p, s) = [\text{Var}(p) + \text{Var}(s) - \text{Var}(n)]/2$ from researcher-clustered variances.

**Next interval before and after adjustment for the next paper’s pivot decile (Supplementary Fig. 4b)**

| Specification | Without adjustment | With adjustment | Share explained |
| --- | --- | --- | --- |
| Baseline | −0.433 (−0.441 to −0.426) | −0.398 (−0.406 to −0.391) | 8.1% |
| + Order fixed effects | −0.108 (−0.115 to −0.101) | −0.065 (−0.072 to −0.057) | 40.0% |
| Before 2016 | −0.599 (−0.613 to −0.585) | −0.479 (−0.492 to −0.465) | 20.1% |

Share explained (%) = 100 × [1 − (estimate with adjustment / estimate without adjustment)].

**Probability of another first-authored paper by pivot decile (%) (Supplementary Fig. 4c)**

| | Within 5 years | | Within 10 years | |
| --- | --- | --- | --- | --- |
| **Pivot decile** | **Baseline** | **+ Order fixed effects** | **Baseline** | **+ Order fixed effects** |
| 1 | 79.91 | 79.91 | 85.85 | 85.85 |
| 2 | 79.10<br>(78.98 to 79.21) | 80.16<br>(80.05 to 80.27) | 85.02<br>(84.89 to 85.15) | 85.91<br>(85.79 to 86.04) |
| 3 | 80.48<br>(80.36 to 80.59) | 80.50<br>(80.39 to 80.62) | 86.12<br>(85.99 to 86.25) | 86.18<br>(86.05 to 86.31) |
| 4 | 81.69<br>(81.57 to 81.81) | 80.77<br>(80.66 to 80.89) | 86.88<br>(86.75 to 87.02) | 86.19<br>(86.06 to 86.33) |
| 5 | 82.18<br>(82.06 to 82.31) | 80.91<br>(80.79 to 81.03) | 87.26<br>(87.12 to 87.40) | 86.32<br>(86.19 to 86.45) |
| 6 | 82.97<br>(82.84 to 83.09) | 81.13<br>(81.01 to 81.25) | 87.77<br>(87.63 to 87.91) | 86.45<br>(86.31 to 86.58) |
| 7 | 83.70<br>(83.57 to 83.83) | 81.25<br>(81.13 to 81.37) | 88.37<br>(88.23 to 88.51) | 86.53<br>(86.40 to 86.67) |
| 8 | 84.76<br>(84.63 to 84.90) | 81.39<br>(81.27 to 81.52) | 89.17<br>(89.03 to 89.32) | 86.59<br>(86.45 to 86.73) |
| 9 | 86.06<br>(85.93 to 86.19) | 81.49<br>(81.36 to 81.61) | 90.31<br>(90.16 to 90.46) | 86.79<br>(86.64 to 86.93) |
| 10 | 87.75<br>(87.61 to 87.89) | 80.96<br>(80.83 to 81.09) | 91.83<br>(91.68 to 91.99) | 86.44<br>(86.29 to 86.59) |

Each point equals the observed bottom-decile share plus the estimated decile coefficient from a linear probability model. Confidence limits reflect uncertainty in the coefficient. Decile 1 is the reference. The 5-year panel covers papers published by June 2020 (10,415,586 papers by 2,208,253 researchers) and the 10-year panel those published by June 2015 (6,457,019 papers by 1,465,292 researchers). Differences in the text use unrounded values.

# Supplementary Table 9 | Same-sample comparison and robustness

Top − bottom pivot decile contrasts in percentile points.

**Same papers, three specifications (Supplementary Fig. 3a)**

| Specification | Interval contrast | Citation contrast |
| --- | --- | --- |
| No fixed effects (raw difference) | 14.38 (14.31 to 14.46) | −4.25 (−4.34 to −4.16) |
| Field × year fixed effects | 14.37 (14.29 to 14.44) | −4.39 (−4.47 to −4.30) |
| + Researcher fixed effects (baseline) | 13.92 (13.84 to 13.99) | −1.61 (−1.69 to −1.52) |

The same 15,419,430 papers in all three specifications.

**Robustness checks (Supplementary Fig. 3b)**

| Check | Interval contrast | Citation contrast | Papers | Researchers |
| --- | --- | --- | --- | --- |
| **Checks on predetermined variables** | | | | |
| Baseline | 13.92 (13.84 to 13.99) | −1.61 (−1.69 to −1.52) | 15,419,430 | 2,923,760 |
| + Publication-order fixed effects | 9.36 (9.29 to 9.44) | −2.12 (−2.20 to −2.03) | 15,419,430 | 2,923,760 |
| Second papers excluded | 9.53 (9.44 to 9.62) | −2.55 (−2.65 to −2.44) | 11,680,431 | 2,108,528 |
| Researchers who debuted in 1990 or later | 13.41 (13.33 to 13.49) | −1.56 (−1.65 to −1.47) | 13,869,515 | 2,627,717 |
| Researchers who debuted in 2000 or later | 12.51 (12.42 to 12.60) | −1.36 (−1.46 to −1.27) | 11,806,244 | 2,293,620 |
| Researchers who debuted by 2014 (at least 10 years observable) | 14.88 (14.79 to 14.97) | −1.85 (−1.95 to −1.75) | 11,960,674 | 2,085,306 |
| Pivot scores ≥ 0.99 excluded | 12.20 (12.12 to 12.28) | −1.23 (−1.32 to −1.14) | 14,986,738 | 2,851,818 |
| Outcome percentiles with tied values at the mean rank (baseline: lowest rank) | 13.89 (13.81 to 13.97) | −1.50 (−1.58 to −1.43) | 15,419,430 | 2,923,760 |
| **Conditions that change with the interval** | | | | |
| Same papers, + controls for institution change, new institution and change of institution type | 9.74 (9.66 to 9.81) | −1.55 (−1.63 to −1.46) | 15,419,430 | 2,923,760 |
| Only papers without a change of institution from the previous paper | 10.18 (10.08 to 10.28) | −1.69 (−1.80 to −1.58) | 9,892,928 | 2,221,139 |
| Only papers with the same institution confirmed as on the previous paper | 7.30 (7.18 to 7.42) | −0.37 (−0.50 to −0.24) | 7,266,914 | 1,740,238 |
| Only intervals in which the researcher published in other author positions | 12.25 (12.15 to 12.35) | −2.58 (−2.71 to −2.45) | 7,276,978 | 1,747,583 |

# Supplementary Table 9 | Same-sample comparison and robustness (continued)

## Complete five-year citation window (Supplementary Fig. 3c): citation percentile, difference from the bottom decile

| Pivot decile | All papers (baseline) | Published in 2019 or earlier |
| --- | --- | --- |
| 1 | reference | reference |
| 2 | −0.12 (−0.19 to −0.05) | −0.21 (−0.29 to −0.13) |
| 3 | −0.06 (−0.13 to 0.01) | −0.18 (−0.26 to −0.09) |
| 4 | 0.01 (−0.06 to 0.08) | −0.13 (−0.22 to −0.04) |
| 5 | −0.02 (−0.09 to 0.05) | −0.21 (−0.30 to −0.12) |
| 6 | −0.01 (−0.09 to 0.06) | −0.21 (−0.30 to −0.12) |
| 7 | −0.15 (−0.23 to −0.08) | −0.36 (−0.46 to −0.27) |
| 8 | −0.20 (−0.28 to −0.12) | −0.39 (−0.49 to −0.29) |
| 9 | −0.42 (−0.50 to −0.34) | −0.58 (−0.68 to −0.48) |
| 10 | −1.61 (−1.69 to −1.52) | −1.78 (−1.89 to −1.68) |
| **Sample** | | |
| Papers | 15,419,430 | 9,981,764 |
| Researchers | 2,923,760 | 2,129,430 |

# Supplementary Table 10 | Collaboration and coauthors

Top − bottom pivot decile contrasts in percentile points, by group. One model per indicator and outcome with group × pivot-decile interactions and researcher and field × year fixed effects; interval models control for the first author’s own prior citations, citation models also for career age (15,419,430 papers by 2,923,760 researchers).

## Single-authored and coauthored papers (Supplementary Fig. 5a)

| Group | Interval contrast | Citation contrast |
| --- | --- | --- |
| Single-authored | 13.03 (12.79 to 13.26) | −7.20 (−7.46 to −6.95) |
| Coauthored | 14.39 (14.31 to 14.47) | −1.32 (−1.40 to −1.23) |
| Coauthored − single-authored | 1.36 (1.12 to 1.61) | 5.89 (5.62 to 6.15) |

## Number of authors (Supplementary Fig. 5b)

| Authors | Interval contrast | Citation contrast |
| --- | --- | --- |
| 1 (single-authored) | 13.03 (12.79 to 13.26) | −6.55 (−6.80 to −6.30) |
| 2 | 14.31 (14.13 to 14.50) | −2.54 (−2.73 to −2.34) |
| 3 | 14.62 (14.45 to 14.79) | −1.54 (−1.73 to −1.36) |
| 4 | 14.80 (14.63 to 14.98) | −1.21 (−1.40 to −1.02) |
| 5 | 14.67 (14.48 to 14.87) | −1.39 (−1.59 to −1.18) |
| 6 | 14.76 (14.55 to 14.98) | −1.51 (−1.73 to −1.28) |
| 7 | 14.42 (14.18 to 14.67) | −1.05 (−1.31 to −0.78) |
| 8 | 14.04 (13.76 to 14.33) | −1.23 (−1.55 to −0.92) |
| 9 | 13.90 (13.56 to 14.24) | −1.04 (−1.41 to −0.67) |
| 10 | 13.38 (12.98 to 13.78) | −1.65 (−2.09 to −1.22) |
| 11 or more | 13.05 (12.79 to 13.31) | −2.21 (−2.51 to −1.92) |

# Supplementary Table 10 | Collaboration and coauthors (continued)

## Coauthor indicators (Fig. 3a–c; Supplementary Fig. 5c)

| Indicator and group | Interval contrast | Citation contrast |
| --- | --- | --- |
| **Coauthors’ prior citations, highest (Fig. 3a)** | | |
| Single-authored | 13.00 (12.76 to 13.24) | −6.85 (−7.10 to −6.60) |
| Coauthored: low (bottom 30%) | 14.22 (14.08 to 14.36) | −3.32 (−3.47 to −3.18) |
| Coauthored: middle (40%) | 14.64 (14.52 to 14.76) | −0.67 (−0.80 to −0.54) |
| Coauthored: high (top 30%) | 14.17 (14.03 to 14.30) | 0.90 (0.75 to 1.04) |
| High − low | −0.05 (−0.24 to 0.13) | 4.22 (4.02 to 4.42) |
| **Coauthors’ prior publications, highest (Fig. 3b)** | | |
| Single-authored | 12.99 (12.75 to 13.23) | −6.97 (−7.22 to −6.72) |
| Coauthored: low (bottom 30%) | 14.27 (14.13 to 14.41) | −2.84 (−2.98 to −2.69) |
| Coauthored: middle (40%) | 14.55 (14.43 to 14.66) | −0.76 (−0.88 to −0.63) |
| Coauthored: high (top 30%) | 14.20 (14.06 to 14.33) | 0.24 (0.10 to 0.39) |
| High − low | −0.07 (−0.26 to 0.11) | 3.08 (2.88 to 3.28) |
| **Coauthors’ topical proximity, highest (Fig. 3c)** | | |
| Single-authored | 12.90 (12.66 to 13.14) | −7.33 (−7.58 to −7.07) |
| Coauthored: low (bottom 30%) | 11.52 (11.37 to 11.67) | 0.28 (0.12 to 0.44) |
| Coauthored: middle (40%) | 15.52 (15.39 to 15.66) | 1.18 (1.04 to 1.33) |
| Coauthored: high (top 30%) | 17.79 (17.65 to 17.93) | 0.64 (0.48 to 0.79) |
| High − low | 6.27 (6.06 to 6.47) | 0.36 (0.14 to 0.57) |
| **Coauthors’ prior citations, sum (Supplementary Fig. 5c)** | | |
| Single-authored | 13.00 (12.76 to 13.24) | −6.76 (−7.01 to −6.51) |
| Coauthored: low (bottom 30%) | 14.23 (14.09 to 14.37) | −3.30 (−3.45 to −3.15) |
| Coauthored: middle (40%) | 14.68 (14.56 to 14.80) | −0.65 (−0.77 to −0.52) |
| Coauthored: high (top 30%) | 14.11 (13.98 to 14.24) | 0.91 (0.76 to 1.05) |
| High − low | −0.12 (−0.31 to 0.07) | 4.21 (4.01 to 4.41) |
| **Coauthors’ prior publications, sum (Supplementary Fig. 5c)** | | |
| Single-authored | 12.99 (12.75 to 13.23) | −6.82 (−7.07 to −6.56) |
| Coauthored: low (bottom 30%) | 14.28 (14.14 to 14.42) | −2.79 (−2.94 to −2.65) |
| Coauthored: middle (40%) | 14.61 (14.49 to 14.72) | −0.81 (−0.93 to −0.68) |
| Coauthored: high (top 30%) | 14.14 (14.00 to 14.27) | 0.29 (0.14 to 0.43) |
| High − low | −0.14 (−0.33 to 0.04) | 3.08 (2.88 to 3.28) |
| **Coauthors’ topical proximity, sum (Supplementary Fig. 5c)** | | |
| Single-authored | 12.95 (12.71 to 13.19) | −7.03 (−7.28 to −6.78) |
| Coauthored: low (bottom 30%) | 12.65 (12.51 to 12.79) | −1.42 (−1.57 to −1.27) |
| Coauthored: middle (40%) | 15.11 (15.00 to 15.23) | 0.69 (0.57 to 0.82) |
| Coauthored: high (top 30%) | 15.75 (15.61 to 15.89) | 1.38 (1.23 to 1.53) |
| High − low | 3.10 (2.91 to 3.30) | 2.80 (2.59 to 3.01) |

Coauthored papers are cut at the 30th and 70th percentiles of each indicator among coauthored papers. Fig. 3a–c show the full pivot-decile profiles.

# Supplementary Table 11 | Funding records and corresponding authors

Top − bottom pivot decile contrasts in percentile points, by group; models as in Supplementary Table 10.

**Funding record, papers published in 2018–2020 (Fig. 3d)**

| Group | Interval contrast | Citation contrast |
| --- | --- | --- |
| No funding record | 11.94 (11.63 to 12.26) | −3.74 (−4.05 to −3.43) |
| Funding recorded | 12.24 (11.91 to 12.58) | 0.61 (0.29 to 0.93) |
| Recorded − no record | 0.30 (−0.13 to 0.73) | 4.35 (3.94 to 4.77) |

2,057,285 papers. Controls as in Supplementary Table 10 with additional control for log(number of authors).

**Other corresponding author, papers published in 2016–2020 (Supplementary Fig. 5d)**

| Indicator and group | Interval contrast | Citation contrast |
| --- | --- | --- |
| **Prior citations of the other corresponding author** | | |
| First author is the corresponding author | 11.68 (11.39 to 11.97) | −1.91 (−2.20 to −1.63) |
| Other corresponding author: low (bottom 30%) | 13.45 (12.91 to 13.99) | −2.15 (−2.69 to −1.61) |
| Other corresponding author: middle (40%) | 13.65 (13.20 to 14.11) | 0.57 (0.12 to 1.03) |
| Other corresponding author: high (top 30%) | 13.83 (13.33 to 14.33) | 2.23 (1.74 to 2.73) |
| High − low | 0.38 (−0.34 to 1.10) | 4.38 (3.67 to 5.10) |
| **Prior publications of the other corresponding author** | | |
| First author is the corresponding author | 11.68 (11.39 to 11.96) | −1.93 (−2.22 to −1.65) |
| Other corresponding author: low (bottom 30%) | 13.28 (12.73 to 13.84) | −1.57 (−2.13 to −1.02) |
| Other corresponding author: middle (40%) | 13.75 (13.30 to 14.20) | 0.52 (0.07 to 0.97) |
| Other corresponding author: high (top 30%) | 13.75 (13.26 to 14.24) | 1.68 (1.19 to 2.17) |
| High − low | 0.47 (−0.25 to 1.19) | 3.25 (2.53 to 3.98) |
| **Topical proximity of the other corresponding author** | | |
| First author is the corresponding author | 11.70 (11.41 to 11.99) | −1.92 (−2.21 to −1.64) |
| Other corresponding author: low (bottom 30%) | 9.72 (9.05 to 10.38) | 1.00 (0.35 to 1.66) |
| Other corresponding author: middle (40%) | 15.29 (14.75 to 15.84) | 0.85 (0.32 to 1.39) |
| Other corresponding author: high (top 30%) | 17.68 (17.11 to 18.25) | 0.90 (0.33 to 1.47) |
| High − low | 7.96 (7.10 to 8.83) | −0.10 (−0.95 to 0.75) |

Papers with a recorded corresponding author: 2,539,625 (2,469,353 for topical proximity). Papers with another corresponding author are cut at the 30th and 70th percentiles of each indicator.

# Supplementary Table 12 | Publication order and own experience

Top − bottom pivot decile contrasts by group, with researcher and field × year fixed effects; percentile points unless stated.

## Publication order (Fig. 4a,b)

| | First 10 years of researchers who debuted by 2014 (Fig. 4a) | | Full baseline sample (Fig. 4b) | |
|---|---|---|---|---|
| **Order of the first-authored paper** | **Interval contrast** | **Citation contrast** | **Interval contrast** | **Citation contrast** |
| 2nd | 12.62 (12.44 to 12.80) | −3.37 (−3.57 to −3.16) | 19.65 (19.51 to 19.79) | −3.54 (−3.69 to −3.39) |
| 3rd | 5.53 (5.34 to 5.72) | −0.51 (−0.74 to −0.28) | 13.04 (12.88 to 13.19) | −0.95 (−1.11 to −0.78) |
| 4th | 2.98 (2.74 to 3.21) | −0.60 (−0.88 to −0.32) | 9.23 (9.06 to 9.41) | −0.94 (−1.13 to −0.74) |
| 5th | 1.59 (1.31 to 1.87) | −0.92 (−1.26 to −0.58) | 6.53 (6.33 to 6.73) | −1.16 (−1.39 to −0.93) |
| 6th | 0.39 (0.06 to 0.72) | −1.33 (−1.74 to −0.92) | 4.48 (4.25 to 4.71) | −1.51 (−1.77 to −1.24) |
| 7th | 0.48 (0.08 to 0.87) | −1.54 (−2.03 to −1.04) | 3.38 (3.12 to 3.64) | −1.85 (−2.16 to −1.54) |
| 8th | −0.29 (−0.75 to 0.17) | −1.82 (−2.41 to −1.22) | 2.27 (1.98 to 2.56) | −2.41 (−2.76 to −2.06) |
| 9th | −0.45 (−0.98 to 0.08) | −2.43 (−3.12 to −1.73) | 1.76 (1.43 to 2.09) | −2.73 (−3.12 to −2.34) |
| 10th | −0.47 (−1.09 to 0.15) | −1.73 (−2.54 to −0.91) | 1.16 (0.79 to 1.52) | −2.50 (−2.94 to −2.05) |
| 11th or later | −0.25 (−0.63 to 0.14) | −3.77 (−4.30 to −3.24) | −0.16 (−0.35 to 0.03) | −3.65 (−3.89 to −3.40) |

One model per sample and outcome with order × pivot-decile interactions; no controls. Fig. 4a: 7,827,130 eligible papers; Fig. 4b: 15,419,430 papers by 2,923,760 researchers.

## Own prior publications (Fig. 4c)

| Group | Share of eligible papers | Interval contrast | Longest 5% of intervals, percentage points |
|---|---|---|---|
| Low (bottom 30%) | 30.0% | 21.51 (21.36 to 21.65) | 13.47 (13.35 to 13.59) |
| Middle (40%) | 40.0% | 14.09 (13.98 to 14.20) | 7.63 (7.54 to 7.72) |
| High (top 30%) | 30.0% | 6.18 (6.05 to 6.30) | 2.57 (2.49 to 2.65) |
| High − low | | −15.33 (−15.51 to −15.14) | −10.90 (−11.04 to −10.76) |

Groups are cut at the 30th and 70th percentiles of eligible papers. Controls: log(number of authors) (15,419,430 papers).

## Own prior citations (Fig. 4d)

| Group | Share of eligible papers | Interval contrast | Citation contrast |
|---|---|---|---|
| Low (bottom 30%) | 30.0% | 14.01 (13.88 to 14.14) | −1.05 (−1.19 to −0.91) |
| Middle (40%) | 40.0% | 16.82 (16.70 to 16.93) | −0.07 (−0.19 to 0.05) |
| High (top 30%) | 30.0% | 11.19 (11.06 to 11.32) | −4.93 (−5.07 to −4.78) |
| High − low | | −2.81 (−3.00 to −2.63) | −3.88 (−4.08 to −3.68) |

Groups are cut at the 30th and 70th percentiles of eligible papers. Controls: log(number of authors); citation models also career age (15,419,430 papers). Papers whose first author has no prior citations (22.6% of eligible papers) are in the low group.